\documentclass[longauth]{aa}  
\usepackage{keyval}

\usepackage{xcolor}

\usepackage{placeins}
\usepackage{graphicx}
\usepackage{txfonts}
\usepackage{lipsum}
\usepackage{subcaption}         
\usepackage{lscape}            
\usepackage{placeins}
\usepackage[colorlinks=true, linkcolor=blue, citecolor=blue, urlcolor=blue, breaklinks=true]{hyperref}

\usepackage{xspace}
\newcommand{\barolo}{\texttt{${}^{3\text{D}}$Barolo}\xspace}

\AtBeginDocument{%
  \let\linenumbers\nolinenumbers
  \nolinenumbers
}

\begin{document}
\titlerunning{A close look at a colliding starburst pair at cosmic noon}
\authorrunning{Liu et al.}

   \title{A close look at a colliding starburst pair at cosmic noon with ALMA and JWST. I}

   \subtitle{Smooth and compact gaseous disks with signs of starburst-driven feedback}

\author{
    Zhaoxuan Liu\inst{1,2,3,4} \corrauth{zhaoxuan.liu@ipmu.jp}\and
    John D. Silverman\inst{2,3,4,5} \email{john.silverman@ipmu.jp}\and
    Emanuele Daddi\inst{1} \email{emanuele.daddi@cea.fr}\and
    Qinyue Fei\inst{6} \email{qyfei.astro@gmail.com}\and
    Daizhong Liu\inst{7} \email{dzliu@pmo.ac.cn}\and
    J{\'e}r{\'e}my Fensch\inst{8} \email{jeremy.fensch@ens-lyon.fr}\and
    Annagrazia Puglisi\inst{9} \email{a.puglisi@soton.ac.uk}\and
    Alvio Renzini\inst{10} \email{alvio.renzini@oapd.inaf.it}\and
    Andreas Faisst\inst{11} \email{afaisst@ipac.caltech.edu}\and
    Andrew J. Bunker\inst{12} \email{andy.bunker@physics.ox.ac.uk}\and
    Qing-Hua Tan\inst{7} \email{qhtan@pmo.ac.cn}\and
    Daichi Kashino\inst{13} \email{daichi.kashino@nao.ac.jp}\and
    Crystal L. Martin\inst{14} \email{cmartin@physics.ucsb.edu}\and
    Jorryt Matthee\inst{15} \email{jorryt.matthee@ist.ac.at}\and
    Mark Sargent\inst{16} \email{mark.sargent@epfl.ch}\and
    Xuheng Ding\inst{17} \email{dingxh@whu.edu.cn}\and
    Seiji Fujimoto\inst{6,18} \email{seiji.fujimoto@utoronto.ca}\and
    Zeyu Gao\inst{2,19,20} \email{zygao@stu.pku.edu.cn}\and
    Boris S. Kalita\inst{2,4,20} \email{kalita.boris.sindhu@gmail.com}\and
    Jeyhan S. Kartaltepe\inst{21} \email{jsksps@rit.edu}\and
    Amir H. Khoram\inst{22,23} \email{amirhossein.khoram@unibo.it}\and
    Wenke Ren\inst{24} \email{wenkeren.astro@gmail.com}\and
    Giulia Rodighiero\inst{10,25} \email{giulia.rodighiero@unipd.it}\and
    Wiphu Rujopakarn\inst{26,27} \email{rujopakarn@gmail.com}\and
    Kartik Sheth\inst{28} \email{astrokartik@gmail.com}\and
    Takumi S. Tanaka\inst{2,3,4} \email{tanaka-takumi949@g.ecc.u-tokyo.ac.jp}\and
    Francesco Valentino\inst{29,30} \email{fmava@dtu.dk}\and
    Chenghao Zhu \inst{3,31} \email{zchao@icrr.u-tokyo.ac.jp}\and
    Franziska Bruckmann \inst{1} \email{franziska.bruckmann@cea.fr}
}

\institute{
Universit{\'e} Paris-Saclay, Universit{\'e} Paris Cit{\'e}, CEA, CNRS, AIM, F-91191 Gif-sur-Yvette, France \and
    Kavli Institute for the Physics and Mathematics of the Universe (Kavli IPMU, WPI), UTIAS, Tokyo Institutes for Advanced Study, University of Tokyo, Chiba, 277-8583, Japan 
    \and 
    Department of Astronomy, School of Science, The University of Tokyo, 7-3-1 Hongo, Bunkyo, Tokyo 113-0033, Japan \and
    Center for Data-Driven Discovery, Kavli IPMU (WPI), UTIAS, The University of Tokyo, Kashiwa, Chiba 277-8583, Japan \and
    Center for Astrophysical Sciences, Department of Physics \& Astronomy, Johns Hopkins University, Baltimore, MD 21218, USA \and
    David A. Dunlap Department of Astronomy and Astrophysics, University of Toronto, 50 St. George Street, Toronto, Ontario, M5S 3H4, Canada \and
    Purple Mountain Observatory, Chinese Academy of Sciences, 10 Yuanhua Road, Nanjing 210023, China \and
    ENS de Lyon, Universit{\'e} Lyon 1,  CNRS, CRAL, UMR 5574, Lyon, France \and
    School of Physics and Astronomy, University of Southampton, Highfield SO17 1BJ, UK \and
    INAF - Osservatorio Astronomico di Padova, Vicolo dell'Osservatorio 5, I-35122 Padova, Italy \and
    Caltech/IPAC, 1200 E. California Blvd. Pasadena, CA 91125, USA \and
    Department of Physics, University of Oxford, Denys Wilkinson Building, Keble Road, Oxford OX13RH, U.K. \and
    National Astronomical Observatory of Japan, 2-21-1 Osawa, Mitaka, Tokyo 181-8588, Japan \and
    Department of Physics, University of California, Santa Barbara, Santa Barbara, CA 93106, USA \and
    Institute of Science and Technology Austria (ISTA), Am Campus 1, 3400 Klosterneuburg, Austria \and
    Institute of Physics, Laboratory of Astrophysics, {\'E}cole Polytechnique F{\'e}d{\'e}rale de Lausanne (EPFL), Observatoire de Sauverny, Versoix CH-1290, Switzerland \and
    School of Physics and Technology, Wuhan University, Wuhan 430072, China \and
    Dunlap Institute for Astronomy and Astrophysics, 50 St. George Street, Toronto, ON M5S 3H4, Canada \and
    Department of Astronomy, School of Physics, Peking University, 5 Yiheyuan Road, Beijing 100871, People’s Republic of China \and
    Kavli Institute for Astronomy and Astrophysics, Peking University, Beijing 100871, People’s Republic of China \and
    Laboratory for Multiwavelength Astrophysics, School of Physics and Astronomy, Rochester Institute of Technology, 84 Lomb Memorial Drive, Rochester, NY 14623, USA \and
    Dipartimento di Fisica e Astronomia, Universit{\`a} di Bologna, Via Gobetti 93/2, I-40129, Bologna, Italy \and
    INAF, Astrophysics and Space Science Observatory Bologna, Via P. Gobetti 93/3, I-40129 Bologna, Italy \and
    Shanghai Astronomical Observatory, Chinese Academy of Sciences, Shanghai, China \and
    Department of Physics and Astronomy, Universit{\`a} degli Studi di Padova, Vicolo dell'Osservatorio 3, I-35122, Padova, Italy \and
    Department of Physics, Faculty of Science, Chulalongkorn University, 254 Phayathai Road, Pathumwan, Bangkok 10330, Thailand \and
    National Astronomical Research Institute of Thailand, 260 Moo 4, T. Donkaew, A. Maerim, Chiangmai 50180, Thailand \and
    Aix Marseille Univ, CNRS, CNES, LAM, Marseille, France \and
    Cosmic Dawn Center (DAWN), Denmark \and
    Niels Bohr Institute, University of Copenhagen, Jagtvej 128, DK-2200 Copenhagen N, Denmark \and
    Institute for Cosmic Ray Research, The University of Tokyo, 5-1-5 Kashiwanoha, Kashiwa, Chiba 277-8582, Japan
}
   \date{Accepted December 9, 2026}

  \abstract
   {Major mergers are expected to trigger rapid bursts of star formation and accelerate galaxy mass assembly, yet their spatially resolved effects and the mechanisms triggering starbursts at $z>1$ remains poorly understood.}
   {We investigate the gas, dust, and stellar components of a major-merger-induced double starburst named PACS-787 in the COSMOS field at $z=1.525$ to characterize how bulges, disks, and feedback operate during the first passage.} 
   {We combine high-resolution ALMA and JWST/NIRCam imaging down to 0.035$^{\prime\prime}$ (corresponding to 300 pc at z=1.5) to derive stellar and gas masses, sizes, Sérsic indices, dust properties, and molecular gas kinematics. CO ($J$=5--4) provides spatially resolved gas distributions and velocity fields, while VLA data trace past AGN activity. We also model the far-infrared dust continuum to explore the integrated dust and gas properties of both galaxies, using their CO ($J$=5--4) flux ratio to assist the decomposition of the blended emission.}
   {The system exhibits diverse structures, including obscured starbursting nuclei, unobscured tidal features, clumps, a stellar bridge, and diffuse stripped components potentially tracing the early formation of a stellar halo. Both galaxies host compact and smooth star-forming regions embedded in rotating gaseous disks that have survived the first passage. In the eastern galaxy, paired non-circular molecular components and additional line wings favor a bipolar outflow, demonstrating possible strong feedback coexisting with efficient, centrally concentrated star formation. Radio jets located $\sim20$ kpc from the pair indicate past AGN activity, yet no significant AGN contribution is seen in the radio and far-infrared regime in the current starburst phase. }
   {PACS-787 demonstrates that a colliding gas-rich massive major merger at cosmic noon can simultaneously lead to compact bulges forming within intact disks, outflows accompanying efficient star formation, and stripped stars building diffuse halos, while AGN feedback appears to limit the larger scale gas accretion rather than directly regulating the starburst.}


   \maketitle

\clearpage
\section{Introduction}

Mergers are considered a key phase, with a short duty cycle, through which most massive galaxies may pass, accelerating their growth and contributing to morphological transformation \citep[e.g.,][]{lotz_galaxy_2008,rodighiero_lesser_2011}. In the local Universe, mergers, particularly major mergers (mass ratio $>$ 0.2), are known to induce significant gas inflows, often concentrated in nuclear regions, leading to gas compression, enhanced turbulence \citep{ellison_galaxy_2008,sargent_molecular_2025}, and often intense star formation, as evidenced by elevated star formation rates (SFRs, \citealt{mihos_gasdynamics_1996}). In addition, merger-driven gravitational torques may drive turbulence toward a compressive mode, leading to an excess of dense gas and thereby enhancing the efficiency of converting gas mass into stars \citep[e.g.,][]{renaud_starbursts_2014}.

Galaxies undergoing such extreme episodes of star formation are referred to as starbursts, characterized by SFRs significantly above those of typical star-forming galaxies (SFGs) of the same stellar mass, such as local Ultraluminous Infrared Galaxies (ULIRGs; \citealt{sanders_ultraluminous_1988,solomon_molecular_1997}). These systems are identified as outliers from the so-called Main Sequence (MS) of SFGs, a tight correlation between stellar mass and star formation rate observed across a broad redshift range \citep[e.g.,][]{daddi_multiwavelength_2007,elbaz_reversal_2007,noeske_star_2007,whitaker_star_2012,speagle_highly_2014}. In this paper, we define starbursts based on their offset from the MS.

The trigger of starbursts at high redshift, however, has long been debated. It was initially argued that the correlation between starbursts and mergers in the local Universe extended to high-redshift systems. This view was largely based on Hubble Space Telescope (HST) imaging in the rest-frame optical, which revealed that many starbursts exhibited merger-like morphologies. However, submillimeter observations by Atacama Large Millimeter/submillimeter Array (ALMA), particularly those at kpc-scale resolution, have shown that many high-redshift starbursts are, in fact, rotation-supported disk systems \citep{rizzo_alma-alpaka_2023,roman-oliveira_regular_2023,ikeda_formation_2026,silverman_under_2026,kaasinen_revealing_2026}, suggesting that star formation in these systems may proceed through mechanisms distinct from classical merger-driven coalescence, even if they are not necessarily isolated.

The advent of the James Webb Space Telescope (JWST) has further refined this picture. Observations in the rest-frame infrared, which primarily trace stellar mass, have revealed that some systems previously classified as mergers at high redshift based on rest-frame UV images are, in fact, isolated disk galaxies heavily obscured by dust in their central starburst regions \citep{bail_jwstceers_2024,tan_situ_2024,faisst_cosmos-web_2025}. Spatially resolved studies combining JWST and ALMA data further support this view \citep{polletta_jwsts_2024, liu_jwst_2024}. In addition, a moderate starburst has been reported to exhibit grand-design spiral arm morphologies, with no signs of ongoing mergers \citep{liu_pah_2025}. 

The widespread presence of isolated systems with highly elevated SFRs from the MS among SFGs at $z \sim 1$-3, commonly referred to as cosmic noon, suggests that smooth gas accretion, rather than mergers, dominates galaxy assembly during this epoch. One of the key differences between galaxies at cosmic noon and their local counterparts is their high gas content \citep{tacconi_evolution_2020}, which is closely linked to the peak of the cosmic star formation history \citep[see][for a review]{madau_cosmic_2014}. Consequently, in an epoch where a Hyperluminous infrared galaxy (HyLIRG; $L_{\text{IR}}>10^{13}~L_\odot$) could be a regularly star forming isolated disk \citep{liu_detailed_2024}, a major-merger-induced starburst may be substantially different from its local counterparts.

In particular, it remains under active investigation how major mergers influence the fueling, structure, and evolution of these systems, and what physical mechanisms govern star formation, gas inflows, and feedback during different interaction stages across cosmic time (e.g., \citealt{di_matteo_star_2007,fensch_high-redshift_2017,li_effect_2025}). Simulations of galaxy mergers generally predict that the most intense bursts of star formation occur primarily around the final coalescence of the merging nuclei \citep{lotz_galaxy_2008}. However, enhanced star formation efficiency is also found during the pre-coalescence phase in cosmological simulations \citep{bottrell_illustristng_2023}. At higher redshift, observations indicate that mergers at $z\sim1.5$ can already reach starburst-level SFRs well before final coalescence \citep{silverman_concurrent_2018,zhong_revisiting_2024}, even for a pair of massive ring galaxies, with one of them being gas poor \citep{khoram_death_2026}. Clarifying the impact of mergers on such extreme starbursts is therefore essential for understanding their contribution to galaxy growth and morphological transformation at high redshift, and for providing further constraints on theoretical models.

Bulge formation through mergers has long been proposed as a fundamental pathway in galaxy evolution \citep{toomre_mergers_1977,barnes_transformations_1992,hernquist_structure_1992}. Intermediate-resolution ALMA observations further suggest that mergers may trigger inside-out growth, particularly by inducing spheroid formation in galactic nuclei \citep{tan_situ_2024}. Simulations likewise indicate that tidal interactions or counter-rotating gas accretion streams can reduce angular momentum, leading to compact, spheroidal starbursts. Such processes have been proposed as one possible pathway toward the formation of cored-stellar distributions and, ultimately, massive quiescent galaxies \citep{dekel_wet_2014}.  In these merging systems, merger-enhanced star formation and black-hole accretion may also drive feedback that redistributes, heats, or removes gas, producing observable signatures such as outflows \citep{hopkins_stellar_2012} and, in some cases, radio jets associated with AGN activity \citep{fabian_observational_2012}. Therefore, understanding such extreme merger systems requires comprehensive high-resolution observations that jointly probe the fuel of star formation (gas), its main products (stars), and by-products (dust), down to kpc scales and below. Additional observations are also essential for characterizing feedback-associated phenomena, including outflows and large-scale jets.

In this paper, we investigate the morphological and feedback properties of the high-redshift starburst system PACS-787, a major-merger-induced double starburst system with prominent gaseous disks that have survived the initial interaction, with the high-resolution ALMA and JWST observations down to 300~pc. A comprehensive analysis, including pixel-by-pixel SED fitting, dynamical modeling, and spatially resolved SFR tracer comparisons, will be presented in a forthcoming companion paper. In Section~\ref{sec: data}, we introduce our multi-wavelength dataset from HST, JWST, ALMA, and VLA and the corresponding data analysis. Section~\ref{sec: modeling} describes our modeling of the galaxies' kinematics, morphology, and radio emissions. The main physical results are presented in Section~\ref{sec: results}, followed by a broader discussion in Section~\ref{sec: discussion}, on implications for feedback mechanisms and the merger sequence. Throughout this work, we adopt a \citet{chabrier_galactic_2003} IMF and a standard $\Lambda$CDM cosmology with $H_0 = 70$ km s$^{-1}$ Mpc$^{-1}$, $\Omega_\Lambda = 0.7$, and $\Omega_\mathrm{M} = 0.3$.


\section{Observations of PACS-787}\label{sec: data}

\begin{table*}
    \caption{Summary of ALMA observations utilized in this work.}
    \label{tab: observations}
    \resizebox{\textwidth}{!}{%
    \begin{tabular}{ccccccccc}
        \hline
       \textbf{Proposal ID} & \textbf{Band} & \textbf{Line}\footnotemark{} & \textbf{Continuum} & \textbf{Velocity resolution} & \textbf{On-source Time} & \textbf{Beam Size}\footnotemark{} & MRS & \textbf{\boldmath{$\sigma_{\mathrm{rms}}$}}\footnotemark{} \\
        &  & & rest-frame & km/s& minutes & $^{\prime \prime}$ & $^{\prime \prime}$ & $\mu$Jy beam$^{-1}$ \\
        \hline
        \#2019.1.01382.S & 3 & CO ($J$=2--1) & 1.3~mm & 12.7 & 31.752 & 0.51 $\times$ 0.35 & 8.78 & 14.9, 346.1 \\
        \#2021.1.00201.S & 6 & CO ($J$=5--4) & 520~$\mu$m & 5.1 & 129.730 & 0.054 $\times$ 0.043 & 0.92 & 9.8, 267.5 \\
        Combined data set\footnotemark{} & 6 & CO ($J$=5--4) & 520~$\mu$m & 5.1 & 158.458 & 0.070  $\times$ 0.050 & 12.98 & 8.6, 198.9 \\
        \#2015.1.00137.S & 7 &  & 350~$\mu$m & 6.3  & 2.016 & 0.72 $\times$ 0.42 & 16.07 & 146.7 \\
        \hline
    \end{tabular}%
    }
    \vspace{1mm}
    \parbox{\textwidth}{\raggedright
    \textbf{Notes.}\\
    \footnotemark[1] Left blank if no line within the observing frequency. \\
    \footnotemark[2] For continuum image products, adopting Briggs weighting with robust parameter 0.5.\\
	\footnotemark[3] Root mean square (rms) noise of continua and cubes, if available. For cubes, the numbers are calculated from the channel where the line is strongest. The widths of the channel are 20 and 10 $\text{km}\,\text{s}^{-1}$, for CO ($J$=2--1) and CO ($J$=5--4), respectively. \\
    \footnotemark[4] Combined from \#2021.1.00201.S and the moderate and low-resolution observations targeting PACS-787 in \#2016.1.01426.S, to increase the sensitivity and maximum recoverable scale (MRS). The details of \#2016.1.01426.S can be found in Table 1 in \citet{silverman_concurrent_2018}.
    }
\end{table*}

PACS-787 is among the Herschel-detected galaxies at 100/160 $\mu$m with a spectroscopic redshift from FMOS-COSMOS \citep[$z=1.525$;][]{silverman_fmos-cosmos_2015,kashino_fmos-cosmos_2019}. Multi-wavelength observations in the COSMOS field place it as an outlier 12$\times$ above the M$_{*}$--SFR relation at $z\sim$1.5, which is the most significant massive outlier in the sample. This starburst selection criterion, based on distance above the MS, effectively minimizes contamination from massive MS galaxies \citep[cf.][]{magnelli_herschel_2012}, thereby identifying less massive starbursts with relatively high SFRs (e.g., $\sim10^{10}M_{\odot}$ and 200$~M_{\odot}/yr$). Given its brightness in CO ($J$=2--1) and CO ($J$=5--4) among the FMOS-COSMOS sample, moderate resolution ALMA observations ($\sim0.3{^\prime}{^\prime}$) targeting CO ($J$=5--4) were conducted, characterizing PACS-787 as an ideal major-merger-induced double starburst (each galaxy of this counter-rotating pair being 8$\times$ above the MS), with prominent gaseous disks that have survived the initial interaction. The selection and primary analysis of PACS-787 are detailed in \citet{silverman_concurrent_2018}.

Since these moderate-resolution observations remain only marginally resolved for both compact starbursting galaxies, we acquired additional ALMA observations to reveal the detailed structure, kinematics, and gas/dust properties of the two colliding galaxies individually. Specifically, we obtained CO ($J$=5--4) data (Proposal \#2021.1.00201.S; PI J. Silverman) with an exceptionally high resolution of $\sim0.04^{\prime\prime}$ and CO ($J$=2--1) data at a resolution of $\sim0.5^{\prime\prime}$ (Proposal \#2019.1.01382.S; PI J. Silverman). Furthermore, as PACS-787 lies within the COSMOS field, it has been observed by eight NIRCam filters from two JWST Cycle 1 programs, CATLAE (PI: C. L. Martin, GO \#1635) and COLA1 (PIs: Matthee \& Naidu, GO \#1933). A complementary HST F814W observation is also available, providing essential rest-frame UV information below the Balmer 3646~\AA\ break. Additionally, we use existing VLA observations at 1.4GHz and 3GHz to supplement our understanding of the radio properties associated with this major merger event. Details of the data reduction and subsequent analyses are provided in the following subsections. 

\begin{figure*}
\centering
\includegraphics[width=16cm]{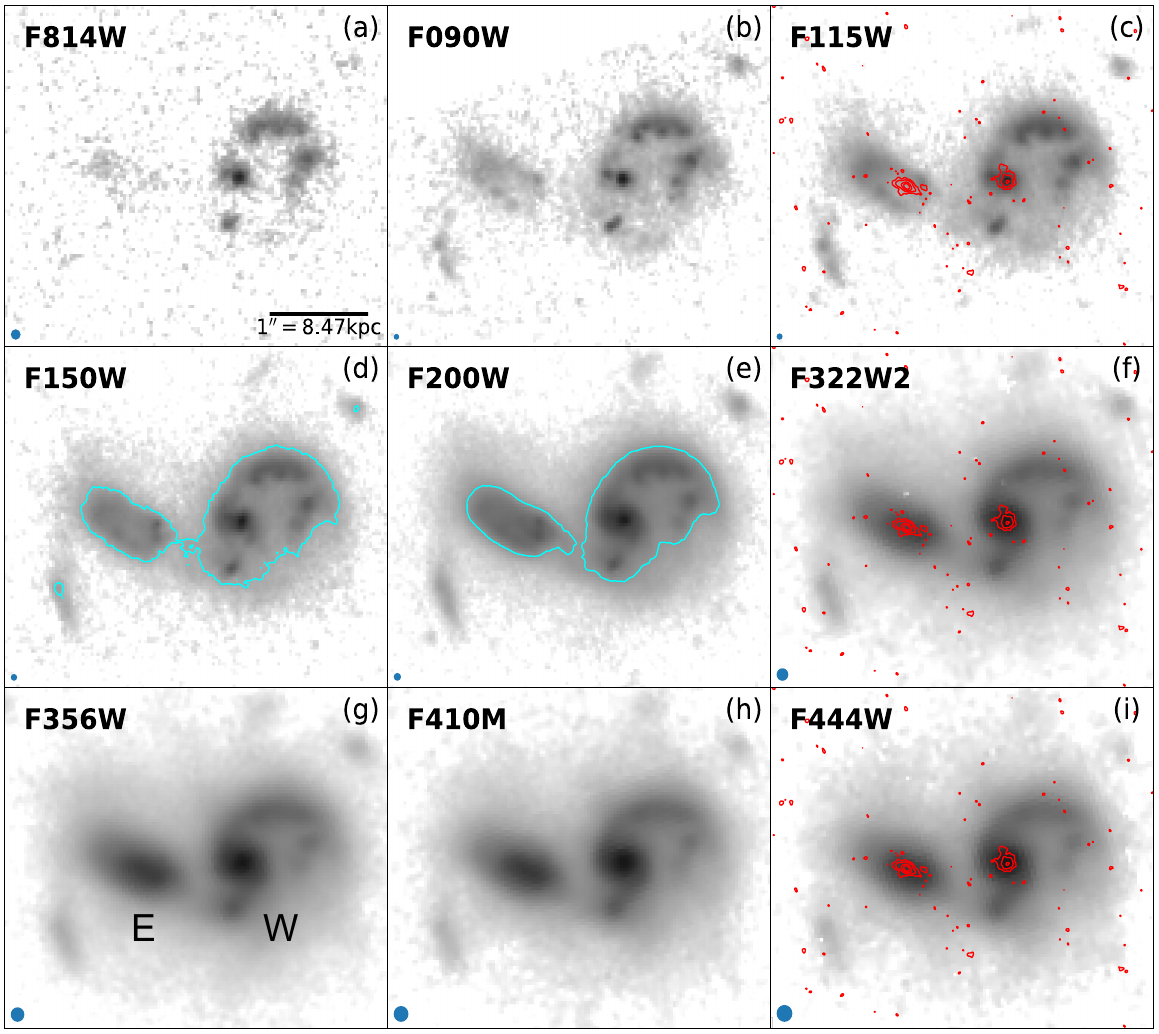}
\caption{HST and JWST observations of PACS-787. Panels show images of different instrument/filter combinations: (a) HST/ACS F814W, (b) JWST/NIRCam F090W, (c) F115W, (d) F150W, (e) F200W, (f) F322W2, (g) F356W, (h) F410M, and (i) F444W images. All panels span the same region of the sky, with north at the top and east to the left. The size of the PSF of each filter is shown in the lower-left corner of each panel. The physical scale of 1 arcsec is 8.47 kpc, as indicated in the lower-right corner in panel a. We highlight the highly dust-obscured starbursting core of the eastern galaxy only appearing at longer wavelengths in the JWST images (panels f-i), which aligns with the Band 6 dust continuum shown in panels c, f, and i (red contours plotted at levels of 3,7,15, and 24$\,\times\,\sigma_{\mathrm{rms}}$, where $\sigma_{\mathrm{rms}} = 8.6\,\mu\mathrm{Jy}\,\mathrm{beam}^{-1}$). We also highlight the possible bridge with cyan lines in rest-frame optical filters, F150W (panel d) and F200W (panel e). The lines are the contours of each image at levels of 10 and 20 $\,\times\,\sigma_{\mathrm{rms}}$, where $\sigma_{\mathrm{rms; F150W}} = 0.014\,\mathrm{MJy}\,\mathrm{sr}^{-1}$ and $\sigma_{\mathrm{rms; F200W}} = 0.008\,\mathrm{MJy}\,\mathrm{sr}^{-1}$.}
\label{fig:JWSTobservations}
\end{figure*}

 \begin{figure}
 \centering
 \includegraphics[width=8cm]{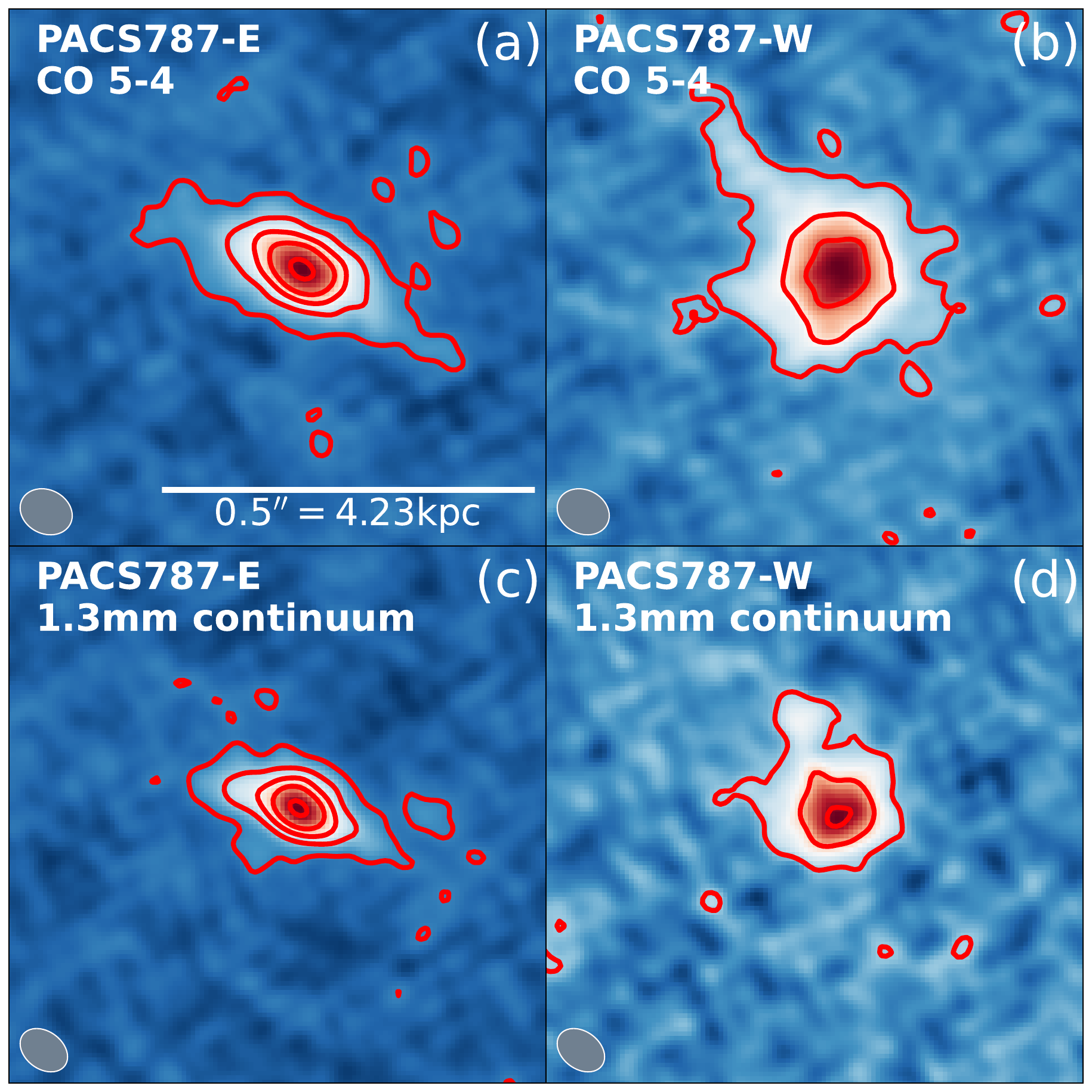}
 \caption{ALMA Band 6 observations of PACS-787. The observations are concatenated by low, moderate and high resolution observations as mentioned in Table.~\ref{tab: observations}. The panels (a, b) are the CO ($J$=5--4) of the two starbursts, and the panels (c, d) are the observed-frame 1.3mm dust continuum maps at Briggs 0.5 weighting. The ALMA beam size is shown in the lower-left corner of each panel. A scale bar of $\sim0.5^{\prime\prime}$ is shown in panel (a) and the size of the field of view of each panel is the same with different central locations of each galaxy as indicated by the red contours in Figure~\ref{fig:JWSTobservations}. The red contours are generated with level lists of [3, 9, 15, 21, 30] $\,\times\,\sigma_{\mathrm{rms}}$ ($\sigma_{\mathrm{rms}}$=0.025$\mathrm{Jy}\,\mathrm{beam}^{-1}\text{km}\,\text{s}^{-1}$, for panel a, $\sigma_{\mathrm{rms}}$=0.015$\mathrm{Jy}\,\mathrm{beam}^{-1}\text{km}\,\text{s}^{-1}$, for panel b) and [3, 9, 15, 22, 32] $\,\times\,\sigma_{\mathrm{rms}}$ ($\sigma_{\mathrm{rms}}$=0.014$\mathrm{MJy}\,\mathrm{beam}^{-1}$, for panel c and d) for each row.}
 \label{fig:ALMAobservations}
 \end{figure}

\subsection{ALMA data reduction} \label{subsec: alma}

For all ALMA observations utilized in this paper, we first recalibrated the data by running \texttt{scriptForPI} using the appropriate versions of the Common Astronomy Software Applications (CASA; \citealt{mcmullin_casa_2007}) standard pipelines, as specified in their QA2 reports.

For Band 6 data, covering CO ($J$=5--4) and its underlying continuum, we combined the high-resolution observation (Proposal \#2021.1.00201.S; PI J. Silverman) with moderate and low-resolution observations (\#2016.1.01426.S; PI: J. Silverman) to produce a dataset with more complete spatial frequency coverage using \texttt{concat} in CASA. This approach compensates for the limited \textit{uv}-plane coverage of the high-resolution data, which restricts sensitivity to larger-scale structures (Maximum recoverable scale, MRS: 0.92$^{\prime \prime}$). For CO ($J$=2--1), we only include the moderate-resolution observation (\#2019.1.01382.S), discarding the Cycle 3 observation at $2^{\prime\prime}$ resolution (Proposal \#2015.1.00861.S; PI J. Silverman) due to its short integration time (300 s), which provides limited benefits for the spatial scale we care about ($<1.5^{\prime\prime}$).

We generated three types of data products: CO line intensity (moment 0) maps, underlying dust continua, and data cubes. Prior to imaging, we measured the line centroid and FWHM (Full Width at Half Maximum) of the CO lines of the two starbursts individually, using the data cubes provided as part of the ALMA QA2 products. We found the eastern galaxy (PACS-787E, as labeled in Figure~\ref{fig:JWSTobservations}.g) to be more edge-on, exhibiting a broader spectral profile overlapping the CO line of the western galaxy (PACS-787W, as labeled in Figure~\ref{fig:JWSTobservations}.g). Thus, after flagging a spectral region of 4$\times$FWHM centered at the PACS-787E line centroid, we imaged the Band 3 and Band 6 continua of both starbursts together, using the \texttt{tclean} algorithm in multifrequency synthesis (\texttt{mfs}, \citealt{conway_multi-frequency_1990}) mode on the remaining channels. Before generating moment 0 maps and cubes, we subtracted the dust continua in the \textit{uv}-plane using \texttt{uvcontsub}. Due to differing spectral ranges, to enhance the signal-to-noise ratio (S/N) of each moment 0 map, we generate them accounting for the shape of each galaxy's spectra by collapsing the channels spanning a frequency range of 2$\times$FWHM centered at each line centroid, followed by imaging with \texttt{tclean} in \texttt{mfs} mode. This method, outlined by \citet{akins_alma_2022}, maximizes the S/N prior to cleaning, improving sensitivity to faint and/or diffuse emissions. We also manually checked that all signals and minimal noise have been selected in the collapsed channels. To study the gas kinematics, we produced CO line cubes using \texttt{tclean} in \texttt{cube} mode with velocity resolutions of 10, 20, 40, and 80 km/s\footnote[1]{10 km/s is not available for CO ($J$=2--1) due to native observing configuration limitations.}. All products were created using both robust Briggs weighting (Briggs factor = 0.5; \citealt{briggs_high_1995}) and natural weighting. Further details of the \texttt{tclean} parameters are provided in \citet{liu_pah_2025}. Additionally, we recalibrated and created the ALMA Band 7 continuum from Proposal \#2015.1.00137.S (PI: N. Scoville) at $\sim0.5^{\prime\prime}$ resolution, following the same procedure described above. 

Details of all observations are summarized in Table~\ref{tab: observations}. The contours of the Band 6 dust continuum of both galaxies are shown in Figure~\ref{fig:JWSTobservations}, together with the JWST images introduced below, to highlight their morphology relative to their stellar counterparts. Separated panels for the CO ($J$=5--4) emission and the underlying dust continuum for each galaxy are presented in Figure~\ref{fig:ALMAobservations}, emphasizing their detailed morphologies.

\subsection{HST and JWST observations}
PACS-787 was observed in NIRCam parallel mode using filters F090W, F115W, F150W, F322W2, F410M, and F444W through the program CATLAE (PI: C. L. Martin, GO \#1635). Since the total integration times are shorter than those in COLA1 (PIs: Matthee \& Naidu, GO \#1933), and the two programs have different observational angles, we discarded the duplicated filters in CATLAE. Thus, we calibrated the F090W, F322W2, F410M, and F444W filters, with exposure times of 4,423.55s, 2,211.775s, 4,423.55s, and 2,211.775s, respectively. We utilized the CDRS file \texttt{jwst\_1299.pmap} for data reduction. Starting from the stage 2 files obtained from the JWST archive, we performed background subtraction, 1/$f$ stripe noise removal, and a second round of background subtraction using \texttt{photutils v1.12.0} to produce the stage 3 products for each exposure.

Prior to stage 3, we ran an automated version of \texttt{SExtractor}\footnote[2]{\href{https://github.com/1054/Crab.Toolkit.SExtractorPlus}{https://github.com/1054/Crab.Toolkit.SExtractorPlus}} \citep{bertin_sextractor_1996} on the \texttt{cal} files to generate a galaxy catalog, cross-matched with the COSMOS2020 catalog to create a reference for the \texttt{TweakReg} step. In stage 3, we used the drizzle algorithm to stack the images, resampling them to 30~mas/pixel using the \texttt{JWST Pipeline v1.14.0}\footnote[3]{\href{https://github.com/spacetelescope/jwst}{https://github.com/spacetelescope/jwst}}.

Through COLA1, PACS-787 was observed with NIRCam filters F115W, F150W, F200W, and F356W for direct imaging. Pa$\beta$ and [Fe II] lines were targeted in wide-field slitless spectroscopy (WFSS) mode using F356W, with an integration time of 2 hours. The image data reduction is detailed in \citet{torralba-torregrosa_anatomy_2024}, while the reduction and analysis of the WFSS data for PACS-787 will be presented in Liu et al. (in preparation). 

We also retrieved the HST F814W cutout from the data archive of the COSMOS HST Treasury Project \citep{koekemoer_cosmos_2007}. For all image data sets from JWST and HST, we refined the astrometry using the COSMOS2020 catalog and the galaxy catalogs generated by \texttt{SExtractor}. No significant offset larger than 1 pixel was found. The cutouts of PACS-787 of the final reduced images are presented in Figure~\ref{fig:JWSTobservations}.

\subsection{VLA observations}

PACS-787 exhibits strong radio emission in the two nuclei and also at a site 20~kpc away, robustly detected by the VLA 1.4 GHz and 3GHz survey conducted in the COSMOS field. We retrieved the corresponding images using the COSMOS cutout tool\footnote[4]{COSMOS Cutouts, available at \url{https://irsa.ipac.caltech.edu/data/COSMOS/index_cutouts.html}}. Details of the data reduction processes for the 1.4 GHz and 3 GHz images are described in \citet{schinnerer_vla-cosmos_2010} and \citet{smolcic_vla-cosmos_2017}, respectively. The beam sizes of these observations are 2.5$^{\prime \prime}$ $\times$ 2.5$^{\prime \prime}$ and 0.75$^{\prime \prime}$ $\times$ 0.75$^{\prime \prime}$. These radio data are used later in Section~\ref{subsec: radio} to examine the large-scale radio morphology and to evaluate potential AGN-related influence on the system.

\section{Analysis}\label{sec: modeling}

\subsection{Spergel modeling}\label{subsec: spergel}

\begin{figure*}
\centering
\includegraphics[width=16cm]{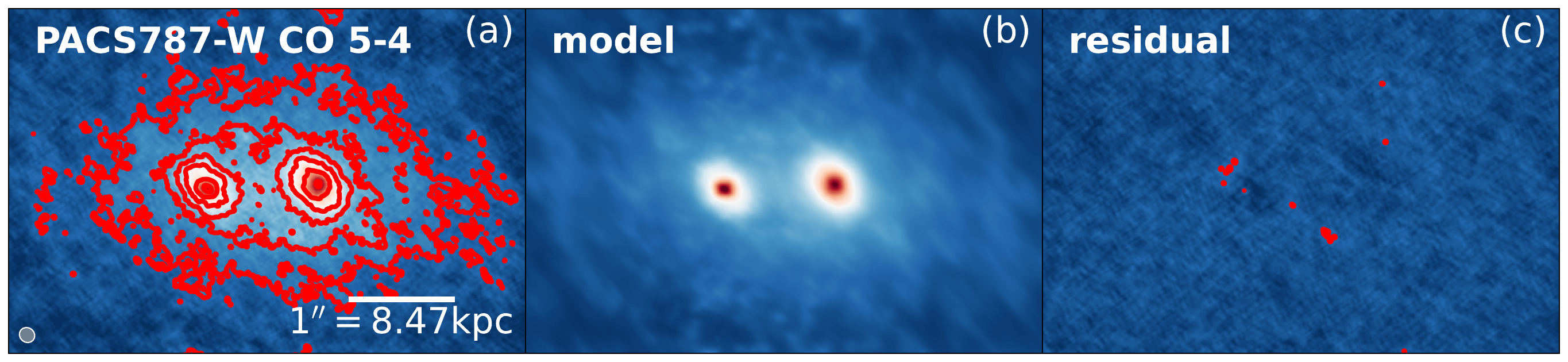}
\caption{The raw image, model, and residual of the Spergel model fitting to the visibility, focusing on the western galaxy. The red contours in panel (a) are plotted at levels of 4, 9.5, 15, 13, 23, 35, and 54$\,\times\,\sigma_{\mathrm{rms}}$, where $\sigma_{\mathrm{rms}} = 0.014\mathrm{Jy}\,\mathrm{beam}^{-1}\,\text{km}\,\text{s}^{-1}$. In panel (c), the residual associated with the western galaxy peaks south of the model shown in panel (b), while the central region of the western galaxy remains largely free of significant residuals.}
\label{fig:spergel}
\end{figure*}

The morphology of submillimeter galaxies measured in the image plane is well known to be affected by the cleaning strategy and the restored beam. Therefore, we model the data directly in the $uv-$plane using the Spergel profile \citep{spergel_analytical_2010}, which closely approximates a S\'ersic function but has the advantage of being analytically Fourier-transformable. This approach has been extensively tested on multiple ALMA data sets of high-redshift galaxies by \citet{tan_fitting_2024}.

We exported the ALMA visibilities of dust continua and CO lines in \texttt{uvfits} format using \texttt{exportuvfits} in \texttt{CASA} and converted them to $uv-$tables using the \texttt{fits\_to\_uvt} task in \texttt{GILDAS}. We worked directly with the raw data, splitting dust continua and lines using the method described in Sec.~\ref{subsec: alma}, but without concatenating the visibilities from separate observations\footnote[5]{Although one could in principle concatenate all SPWs and then split them before exporting, this often causes \texttt{exportuvfits} to fail. The underlying reason remains unclear. In addition, the \texttt{fits\_to\_uvt} task only accepts one SPW at a time, so exporting each SPW separately ensures full compatibility.}. We then used \texttt{uv\_continuum} and \texttt{uv\_merge} to collapse channels in each spectral window (SPW) and combine all SPWs to construct the dust continua. For the lines, we first used \texttt{uv\_merge} to combine the SPWs and then collapsed the channels over a velocity width of $2\times$FWHM using \texttt{uv\_average}, consistent with the channels used for the moment-0 maps. Because each galaxy occupies different spectral channels, we obtained two sets of visibilities to model the CO ($J$=5--4) and CO ($J$=2--1) lines separately for the two galaxies.

\begin{figure*}[htbp]
 \centering
 \begin{subfigure}[b]{0.48\textwidth}
     \centering
     \includegraphics[width=\textwidth]{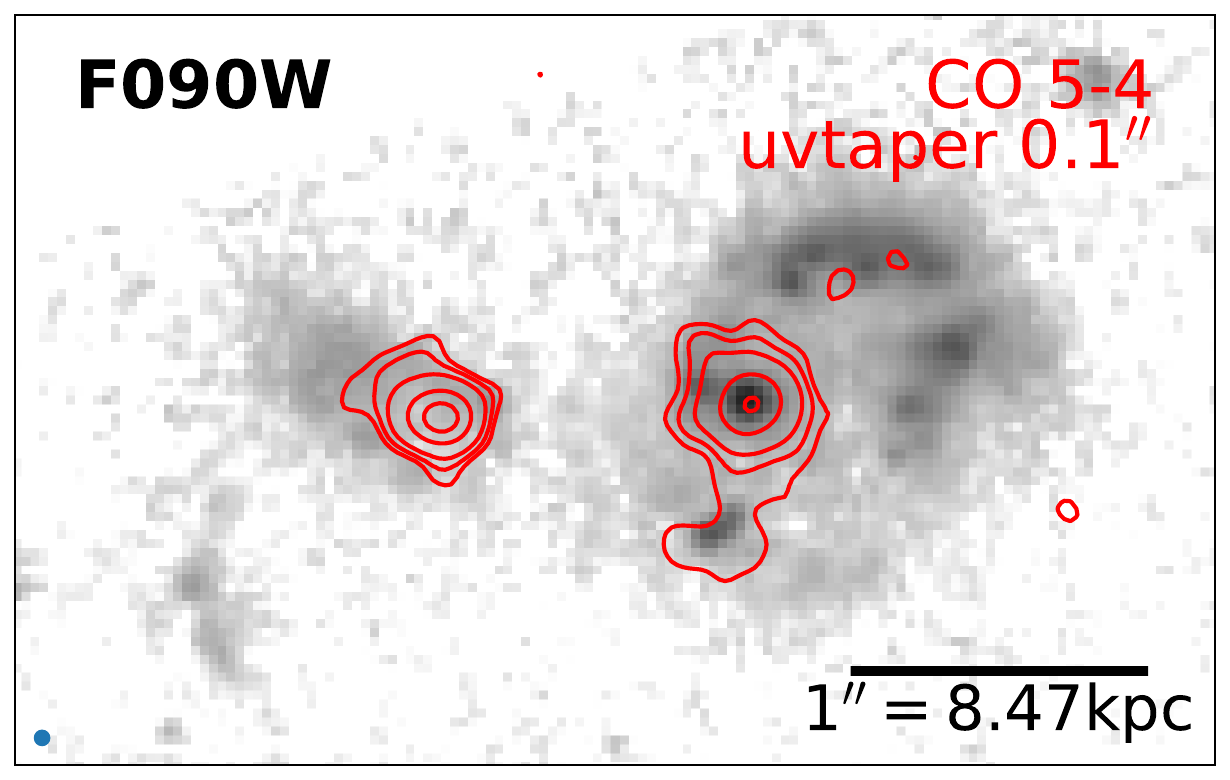}
     \label{fig:uvtaper_01}
 \end{subfigure}
 \hfill 
 \begin{subfigure}[b]{0.48\textwidth}
     \centering
     \includegraphics[width=\textwidth]{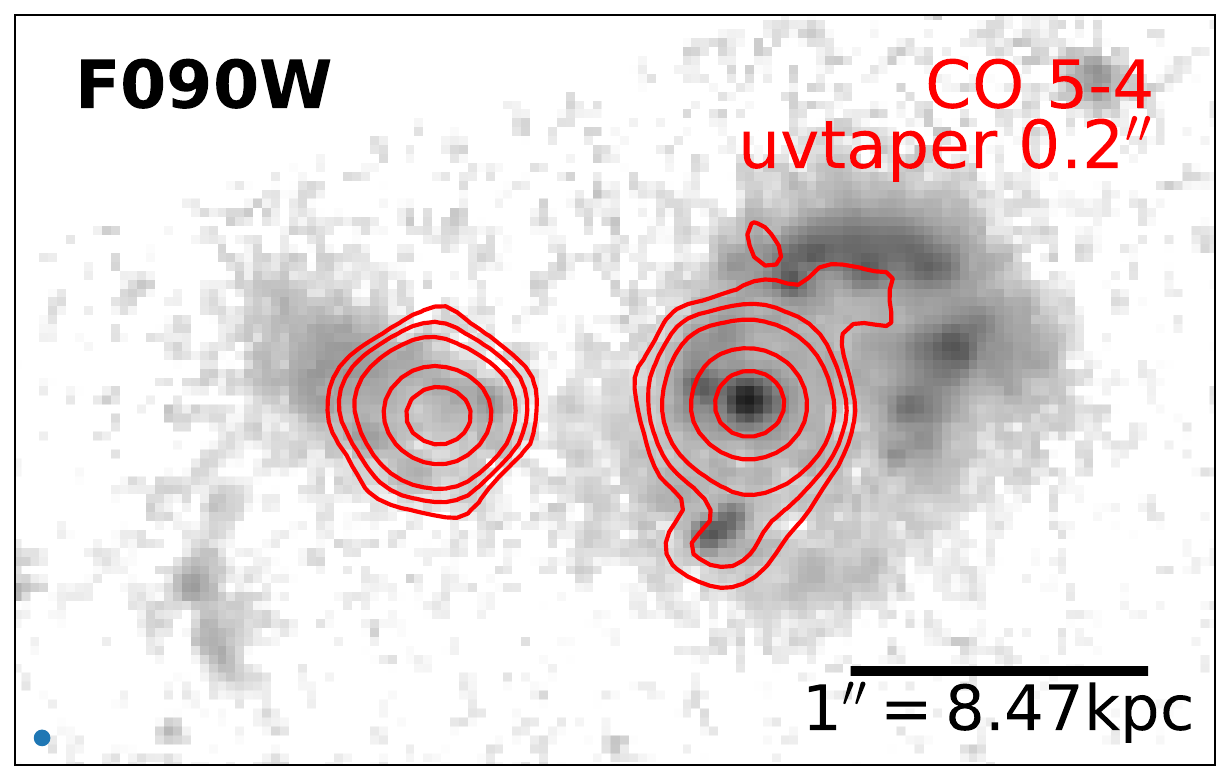}
     \label{fig:uvtaper_02}
 \end{subfigure}
 
 \caption{CO ($J$=5--4) contours for PACS-787W with Briggs weighting (0.5) and different $uv$-tapering scales with the JWST F115W image as the background. Left: 0.1$^{\prime\prime}$ uv-tapering with red contour levels of [3, 5, 9, 25, 45] $\,\times\,\sigma_{\mathrm{rms}}$, where $\sigma_{\mathrm{rms}} = 0.018$ $\mathrm{Jy}\,\mathrm{beam}^{-1}\text{km}\,\text{s}^{-1}$. Right: Same as the left panel, but for 0.2$^{\prime\prime}$ $uv$-tapering with $\sigma_{\mathrm{rms}} = 0.021$ $\mathrm{Jy}\,\mathrm{beam}^{-1}\text{km}\,\text{s}^{-1}$.}
 \label{fig:uvtaper}
\end{figure*}

We began modeling with the highest-resolution observations, i.e., the CO ($J$=5--4) line and its underlying continuum. Initial guesses for the positions, radii, fluxes, and position angles were obtained from image-plane fits using \texttt{CARTA}. The Spergel fits converged well for both galaxies, leaving only minimal on-source residuals for CO ($J$=5--4) (e.g., the fit to the western galaxy shown in Figure~\ref{fig:spergel}). Outside the source, however, we identified a relatively strong residual feature south of the western nucleus in the visibilities focused on that galaxy (Figure~\ref{fig:spergel}.c). This feature is absent in the image plane shown in Figure~\ref{fig:ALMAobservations}.b but may correspond to weak emission on slightly larger scales. Re-running \texttt{tclean} in \texttt{CASA} with a \texttt{uvtaper} of 0.$1^{\prime\prime}$ recovers this structure in the image plane, coinciding with a bright stellar clump south of the western nucleus as shown in Figure~\ref{fig:uvtaper} (left). Applying a larger \texttt{uvtaper} of $0.2^{\prime\prime}$ reveals an additional, fainter structure ($3\sigma$) to the north (Figure~\ref{fig:uvtaper}, right), which is barely noticeable at a $4\sigma$ level in Figure~\ref{fig:spergel}. We present a detailed quantitative discussion of these features in Section~\ref{subsec:ism}.

The resulting Spergel shapes are then fixed when modeling the CO ($J$=2--1) line and the dust continua at Bands 3 and 7, having lower resolution. Because the ALMA PSF is determined entirely by the baseline distribution, which is precisely known, fixing the morphology allows us to measure flux from the same spatial regions and ensures fair comparisons across observations in different spatial resolutions. We assume that the morphologies of dust continua and CO transitions are similar and that any variations are negligible in observations at beam sizes larger than 0.5$^{\prime\prime}$. The residual of dust continua show no coherent pixels with flux higher than 4$\sigma_\mathrm{rms}$. For CO ($J$=2--1), however, the residual of the western galaxy exhibits weak, tentative structures at the location of the aforementioned clump (Figure~\ref{fig:co21}).

Finally, the shape parameters (radii and Spergel index $\nu$) and fluxes obtained from the Spergel modeling can be converted into their S\'ersic equivalents (radii and S\'ersic index $n$) using the simulation-based approximations from \citet{tan_fitting_2024}. This empirical calibration incorporates the effects of observational resolution to ensure a robust interpretation from the Spergel model to the S\'ersic model and has been tested through practical applications to high-redshift submillimeter galaxy samples \citep{tan_fitting_2024}. These final results, along with the measured axis ratio (q) between major and minor axes, are summarized in Table~\ref{tab: properties}.

\begin{table*}
    \caption{Measurements and derived properties.}
    \label{tab: properties}
    \resizebox{\textwidth}{!}{%
    \begin{tabular}{cccccc}
        \hline
        Quantity & East & West & Units & Notes \\
        \hline
        $M_*$ & $3.1^{+1.7}_{-1.0}$ & $3.9^{+1.7}_{-0.8}$ & $10^{10}M_{\odot}$ & \texttt{Bagpipes} fitting\\
        $z$ & 1.5256 & 1.5240 & & \citet{silverman_concurrent_2018}\\
        \hline
        $I_{\mathrm{CO}5-4}$ & 3.3 $\pm$ 0.2 & 2.31 $\pm$ 0.06 & $\mathrm{Jy}\,\mathrm{km}\,\mathrm{s}^{-1}$ & CO (5-4) intensity \\
        $L'_{\mathrm{CO}(5-4)}$ & $1.6\pm0.3$ & $1.1\pm0.2$ & $10^{10}\, \mathrm{K}\, \mathrm{km}\, \mathrm{s}{ }^{-1} \,\mathrm{pc}^{2}$ & CO (5-4) luminosity \\        
        $r_{\text{CO}(5-4)}$ & 0.870 $\pm$ 0.009 & 1.035 $\pm$ 0.006 & kpc & Spergel model fitting \\
        $\nu_{\text{CO}(5-4)}$ & -0.55 $\pm$ 0.03 & -0.22 $\pm$  0.06 \\
        $n_{\text{CO}(5-4)}$& 2.9 $\pm$ 0.3 & 1.6 $\pm$ 0.1 & \\
        $q_{\text{CO}}$ & 0.61 $\pm$ 0.06 & 0.90 $\pm$ 0.05&  & axis ratio of CO 5--4\\
        $v_{\mathrm{FWHM; 5-4}}$ & 594 & 235 & $\mathrm{km}\,\mathrm{s}^{-1}$ & CO ($J$=5--4) velocity FWHM \\
        \hline
        $I_{\mathrm{CO}2-1}$ & 0.80 $\pm$ 0.07 & 0.71 $\pm$ 0.05 & $\mathrm{Jy}\,\mathrm{km}\,\mathrm{s}^{-1}$ & CO (2-1) intensity \\
        $L'_{\mathrm{CO}(2-1)}$ & $2.4\pm0.5$ &$2.1\pm0.5	$ & $10^{10}\, \mathrm{K}\, \mathrm{km}\, \mathrm{s}{ }^{-1} \,\mathrm{pc}^{2}$ & CO (2-1) luminosity \\
        $v_{\mathrm{FWHM; 2-1}}$ & 612 & 272& $\mathrm{km}\,\mathrm{s}^{-1}$ & CO ($J$=2--1) velocity FWHM \\        
        \hline
        $S_{1.3\text{mm}}$ & 1.05 $\pm$ 0.06 & 0.74 $\pm$ 0.03 & $\mathrm{mJy}$ & Total flux of the continuum in Band 6\\
        $r_{1.3\text{mm}}$ & 0.808 $\pm$ 0.009 & 0.806 $\pm$ 0.008 & kpc & Spergel model fitting \\
        $\nu_{1.3\text{mm}}$ & -0.62 $\pm$ 0.03 & -0.35 $\pm$  0.07 \\
        $n_{1.3\text{mm}}$& 3.6 $\pm$ 0.4 & 1.9 $\pm$ 0.2 & \\
        $q_{1.3\text{mm}}$ & 0.46 $\pm$ 0.05 & 0.82 $\pm$ 0.08 &  & axis ratio of cont. \\
        \hline
        $S_{0.88\text{mm}}$ & 3.6 $\pm$ 0.2 & 2.6 $\pm$ 0.2 & $\mathrm{mJy}$ & Total flux of the continuum in Band 7\\
        $S_{3.3\text{mm}}$ & 77 $\pm$ 16 & 35 $\pm$ 17 & $\mu\mathrm{Jy}$ & Total flux of the continuum in Band 3\\
        $S_{3\text{GHz}}$ & 70.4 $\pm$ 4.0 & 52.0 $\pm$ 3.9 & $\mu\mathrm{Jy}$ & Total flux in 3GHz; \citet{silverman_concurrent_2018}\\                
        \hline
        $T_{\text{dust}}$ & $50^{+4}_{-4}$ & $44^{+5}_{-4}$ & K & From dust model fitting \\
		$M_{\text{dust}}$ & $2.0^{+0.2}_{-0.2}$ & $1.5^{+0.2}_{-0.2}$ & $10^9\,M_\odot$ & \\
 		$\beta$ & $1.2^{+0.2}_{-0.2}$ & $1.4^{+0.2}_{-0.2}$ &  &  \\

		$M_{\mathrm{gas;cont}}$ & $7.1^{+0.8}_{-0.8}$ & $5.1^{+0.6}_{-0.6}$ & $10^{10}\,M_\odot$ & \\

		$\alpha_{\mathrm{CO;cont}}$ & $2.5^{+0.7}_{-0.5}$ & $2.1^{+0.7}_{-0.5}$ & $M_\odot\,(\mathrm{K\,km\,s^{-1}\,pc^2})^{-1}$ & $M_{\mathrm{gas;cont}}/L'_{\mathrm{CO}(1-0)}$ \\
        \hline
        $M_{\text{ISM}}$ & $3.7\pm0.8$ &$3.2\pm0.8$ & $10^{10}\, M_{\odot}$ & From CO ($J$=2--1), see method in \citet{silverman_concurrent_2018} \\
        $\mu_{\text{gas}}$ & $1.5^{+0.3}_{-0.7}$ & $0.7^{+0.2}_{-0.2}$ &  \\
        $L_\text{TIR; CO5-4}$ & 5.3 $\pm$ 1.1 & 3.7 $\pm$ 0.7 & $10^{12}L_\odot$ & From CO ($J$=5--4), see method in \citet{liu_jwst_2024} \\        
        $\text{SFR}_\text{CO5-4}$ & 782 $\pm$ 163 & 547 $\pm$ 110 & $M_{\odot}\, \mathrm{yr}^{-1}$ &  \\
        $\tau_{\mathrm{depl}}$ & 47 $\pm$ 14	 & 59 $\pm$ 19& Myr &  \\
        \hline
    \end{tabular}%
    }
\end{table*}

\subsection{Updated stellar masses of individual starbursts}

Stellar mass is a key parameter for galaxies and is crucial for quantifying how elevated the SFR of a starburst is compared to that of normal SFGs. Accurately determining the stellar masses of the two components in this close starburst pair is challenging, as it requires high-resolution imaging to separate the galaxies and near-infrared data that are less affected by dust obscuration from intense star formation and more sensitive to the stellar mass. Before the advent of JWST, stellar masses were estimated using ground-based observations from Subaru and UltraVISTA, reaching rest-frame wavelengths of up to $\sim9000$~\AA, through decomposition techniques \citep{silverman_concurrent_2018}. The eastern galaxy, however, is nearly undetected in those images, even in the reddest band (rest-frame $\sim9000$~\AA), a commonly observed feature in heavily obscured systems \citep{polletta_jwsts_2024, liu_jwst_2024, liu_pah_2025}. This suggests that previous estimates likely underestimated both the stellar mass and the dust attenuation for the eastern galaxy. Here, we update the galaxy-integrated SED fits \citep{silverman_concurrent_2018} for each individual starburst by incorporating high-resolution HST and JWST imaging, all of which clearly resolve the two galaxies with sufficient S/Ns.

To achieve this, we homogenize all images by convolving them to match the resolution of the F444W band and perform aperture photometry to measure the total flux. The PSFs used for the convolution are empirical, constructed by stacking nearby stars within the field of view for each filter using \textit{photutils}.

Apertures are manually chosen to include the total flux while minimizing contamination from the companion galaxy. Photometric uncertainties were first derived from the homogenized error maps and then adjusted to be at least 20\% of the flux, to account for possible systematic uncertainties from the manual aperture selection (which we confirmed to be minor). This treatment also prevents the unrealistically high S/N of JWST data from forcing the SED fitting into an overly narrow parameter space.

We used \texttt{Bagpipes} to fit the UV-NIR SED of the two galaxies, assuming a solar metallicity and a constant star formation history. In the initial run with all nine bands up to observed-frame 4.4~$\mu$m, we noticed possible dust emission contributions to the bands longer than 4~$\mu$m, which cannot be constrained by the current data set (see the full SED in Appendix~\ref{fig:michi2}). This feature is also noticeable in the SED fitting that includes all the photometries of the entire system (Figure 3 in \citealt{silverman_concurrent_2018}). Therefore, we only include 7 bands up to F356W (rest-frame $\sim1.4~\mu$m) in the final run. The updated stellar mass of these two galaxies is given in Table~\ref{tab: properties}, and the best-fit models and posteriors are included in the Appendix~\ref{appendix: sed}. These values are slightly different from the numbers in \citet{silverman_concurrent_2018}, with PACS-787E being higher ($3.1^{+1.7}_{-1.0} \times 10^{10}\,M_\odot$ vs. $1.9^{+0.8}_{-0.4} \times 10^{10}\,M_\odot$) while PACS-787W being lower ($3.9^{+1.7}_{-0.8} \times 10^{10}\,M_\odot$ vs. $8.1^{+1.9}_{-1.7} \times 10^{10}\,M_\odot$). This suggests that the previous ground-based deblending may have contaminated the western galaxy by allocating flux from the eastern component to it.

\subsection{Gas kinematics}
We performed 3D kinematic modeling on the high-resolution CO ($J$=5--4) cube using \barolo \citep{teodoro_3dbarolo_2015}, to characterize the gas kinematics. A tilted-ring model decomposes a rotating gaseous disk into a series of concentric rings with the beam-smearing effect being taken into account and has been widely applied in gas kinematic analyses at both low redshift \citep[e.g.,][]{tan_resolving_2019,fei_dynamics_2023,fei_constraining_2024} and high redshift \citep[e.g.,][]{rizzo_alma-alpaka_2023,rizzo_alma-alpaka_2024,liu_jwst_2024,fei_assessing_2025,tang_alma_2025}.

\begin{figure*}
    \centering
    \includegraphics[width=\textwidth]{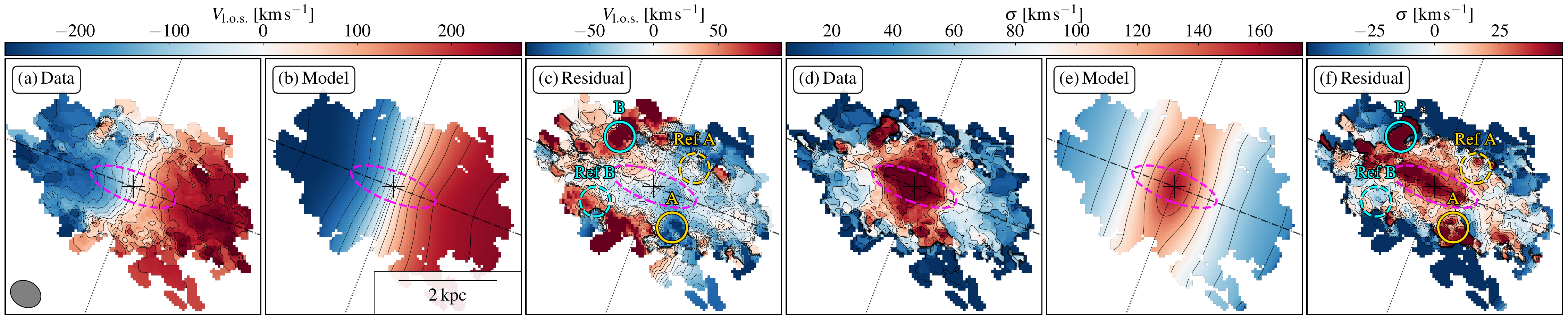}

    \vspace{6pt} 

    \includegraphics[width=\textwidth]{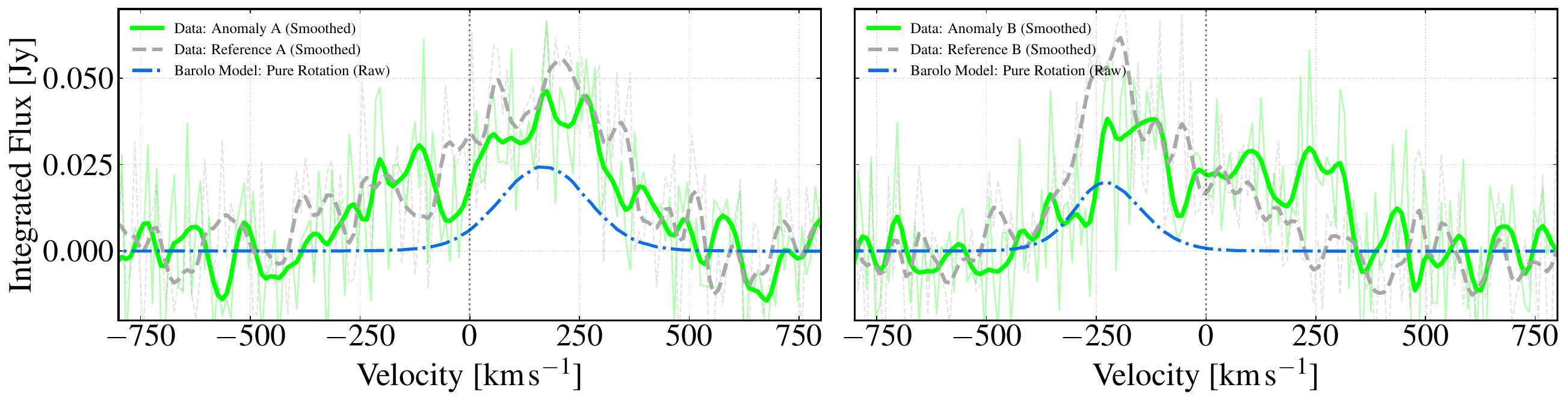}
    \includegraphics[width=\textwidth]{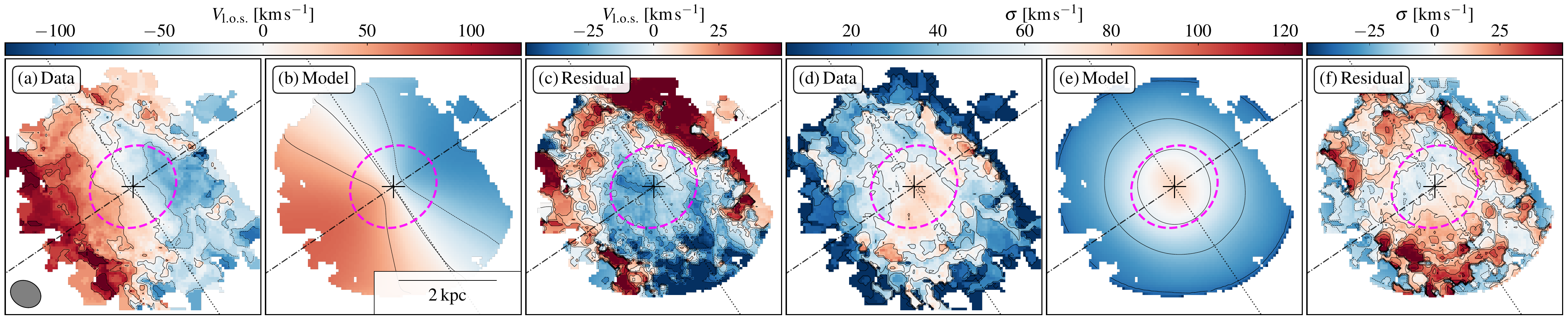}

    \caption{Top: PACS-787E; Bottom: PACS-787W. In each row, panels a-c show the data, model, and residual of the velocity field and panels d-f display the data, model, and residual of the velocity dispersion. The solid and dashed lines are the major and minor axes, respectively. The cross indicates the position of each galaxy. The beams are shown in the bottom left corner of panel a in each row and 2~kpc long scale bars are shown in panel b. The magenta dashed ellipses trace the 4th kinematic ring reconstructed by \barolo at a physical radius of $r \approx 0.9~\mathrm{kpc}$. This specific radius is chosen as a representative scale for both systems, closely matching their respective effective radii ($r_{\mathrm{e}} \approx 0.8~\mathrm{ kpc}$ for PACS-787E and $1.0~\mathrm{ kpc}$ for PACS-787W) derived from the $uv$-plane modeling. In panels (c) and (f) in the top row, we highlight the two identified kinematic anomalies with solid cyan and gold circles, along with two corresponding reference apertures placed symmetrically opposite to the anomalies across the kinematic major axis (dashed circles). The sizes of all apertures are set to half of the FWHM of the beam (0.035$^{\prime\prime}$). The extracted spectra from these regions are displayed in the middle row, where the foreground lime spectra have been smoothed with a Gaussian kernel, and the background grey dashed lines represent the reference positions. The dot-dashed blue line denotes the best-fit model spectrum extracted from the anomaly position.}
    \label{fig:moments}
\end{figure*}

\begin{figure}[t]
    \centering
    \includegraphics[width=0.6\columnwidth]{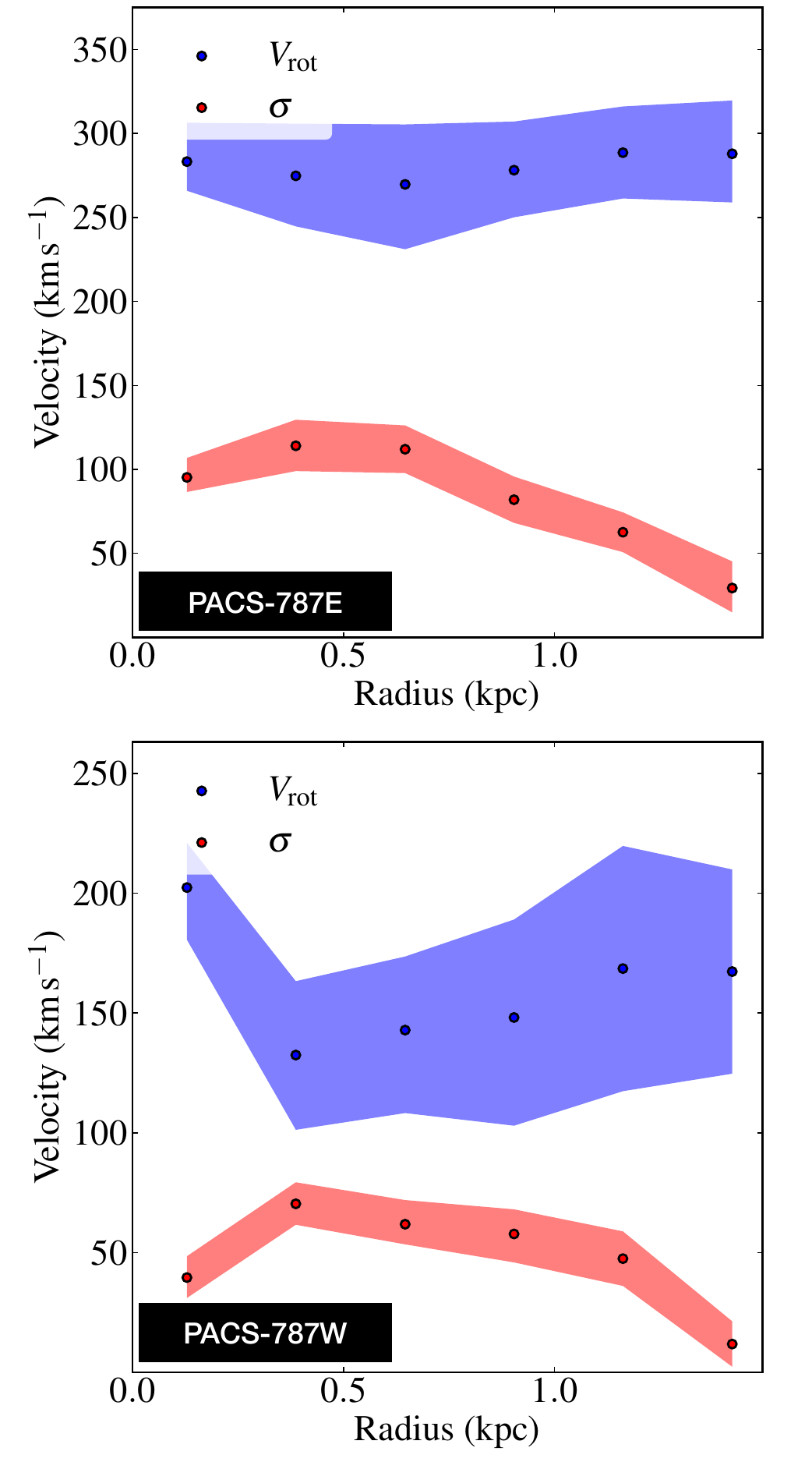}
    \caption{Rotation velocity (blue) and velocity dispersion
    (red) profiles of PACS-787E (top) and PACS-787W (bottom)
    obtained with \barolo. Rotation velocities are corrected
    for inclination. Shaded regions indicate the uncertainties
    estimated using the built-in Monte Carlo method in \barolo.}
    \label{fig:v_sigma}
\end{figure}

Before fitting, we cut the cubes in half to isolate each galaxy geometrically and then set up the fitting parameters for each galaxy. For modeling each galaxy, we adopted six rings with a radial separation of 0\farcs03, consistent with the spatial resolution of the CO cube. We initialized the kinematic center (\texttt{XPOS}, \texttt{YPOS}) and position angle (\texttt{PA}) using the 2D fitting results to the moment 0 map using \texttt{CARTA}. The \texttt{PA} was later fixed manually to match the kinematic map from the initial result. The inclination (\texttt{INC}) was carefully constrained by taking into account both the observed axial ratio and the intrinsic thick-disk geometry based on our 2D morphological fitting, which yields S\'ersic indices of 2.9 and 1.6 for PACS-787E and PACS-787W, respectively. Given these concentrated profiles, a thin-disk approximation is physically inadequate. We instead adopted a more physically motivated intrinsic thickness of $q_0 = 0.5$ for PACS-787E and $q_0 = 0.3$ for PACS-787W to account for their distinct structures. These choices are motivated by the association between centrally concentrated dust emission and intrinsically thick, spheroidal structures reported by \citet{tan_situ_2024}. Under this projection, the inclination $i$ is related to the observed axial ratio $q$ through the formula for an oblate spheroid:

\begin{equation}
    \cos^2 i = \frac{q^2 - q_0^2}{1 - q_0^2} \label{eq:q}
\end{equation}

By substituting the observed axial ratio ($q \sim 0.61$) and the respective $q_0$ into Equation~\ref{eq:q}, we derived an inclination of $i \approx 66^\circ$ for PACS-787E. For PACS-787W with a more face-on appearance ($q \sim 0.9$), this calculation yields $i \approx 27^\circ$. During the fitting process, the rotation velocity (\texttt{VROT}) and velocity dispersion (\texttt{VDISP}) were treated as free parameters. Meanwhile, \texttt{INC} and other geometric parameters, although initially estimated from the 2D fitting, were also allowed to vary freely to account for potential measurement and modeling uncertainties.

To isolate line emission, we used the \texttt{SEARCH} masking option together with the two-stage fitting scheme (\texttt{TWOSTAGE = true}). The primary S/N threshold is defined by \texttt{SNRCUT}, where we adopted a value of 5 to identify high-confidence emission. The algorithm then expands the mask by adding adjacent pixels that exceed a secondary threshold, \texttt{GROWTHCUT = 2}, allowing low-level but spatially coherent signal to be included. We further required at least 30 connected pixels and a minimum of two consecutive channels (\texttt{MINPIX = 30}, \texttt{MINCHANNELS = 2}, 20 km/s) to avoid spurious noise detections. This procedure ensures that only statistically significant, spatially contiguous emissions are used to constrain the disk model.

The normalization of the line profile was set to \texttt{LOCAL}, a choice that allows the algorithm to estimate the flux in each ring from local data rather than a global intensity scale. We included asymmetric drift to account for a contribution to gas motions from thermal pressure support. With this correction, we obtain the circular velocity in addition to the rotation velocity, the former of which solely traces the gravitational potential. We also adjusted the scale height of the disk ($Z_0$) from 0.01$^{\prime\prime}$ to 0.05$^{\prime\prime}$, finding that the estimated velocity and dispersion do not change, although the disk model changed. This means that our data cannot constrain $Z_0$, so we used a scale height of 0.05$^{\prime\prime}$ to construct a physically motivated thick-disk configuration for the eastern galaxy and a simpler thin-disk model (0.01$^{\prime\prime}$) for the western galaxy, which is more extended, less bulge-like, and face-on.

The final fitting results are presented in Figure~\ref{fig:moments} and~\ref{fig:v_sigma}, with the position--velocity diagram of PACS-787E provided in Figure~\ref{fig:pv} in the appendix. We identify rotational features in the moment 0 maps of both galaxies, along with relatively low velocity residuals in the central regions compared to higher residuals in the outskirts. The residuals of the velocity dispersion exhibit different patterns in the two galaxies, with one peaking in the outskirts and the other peaking in the center (Figure~\ref{fig:moments}). The former may be due to the lower S/N in the outskirts \citep[e.g.,][]{fujimoto_alma_2021,fei_assessing_2025}. Figure~\ref{fig:v_sigma} further shows that PACS-787W has a lower $V/\sigma$ ratio than PACS-787E, indicating a lower degree of rotational support. We will discuss these results in Section~\ref{subsec:3d}.

As a supplement, to assess the sensitivity to the assumed intrinsic thickness, we also tested $q_0 = 0.1,\,0.2,\,0.3,\,0.4,$ and $0.5$ for both galaxies. At the observed axial ratios, these values correspond to inclinations of $52.8^\circ$--$66.2^\circ$ for PACS-787E and $26.0^\circ$--$30.2^\circ$ for PACS-787W. In these supplementary fits, we fixed each inclination and refitted $V_{\rm rot}$ and $\sigma$, retaining the same data, masks, scale heights, position angles, centers, and systemic velocities for each galaxy. The previously identified residual patterns persisted across these supplementary fits, with only modest changes in the best-fit $V_{\rm rot}$ and $\sigma$, as discussed further in Section~\ref{subsec:stellarfeedback}.

\subsection{Modified-blackbody modeling of the dust emission}
\label{subsec:mcmc}

According to the results of the Spergel modeling, the dust profiles of the two starbursts are compact ($<$1 kpc), possibly physically linked to their elevated star formation activity. This compactness poses challenges for studying the spatial variation of dust properties, namely dust temperature ($T_\text{dust}$), emissivity ($\beta$), and dust mass ($M_\text{dust}$), within each starburst, due to the relatively large beam sizes of the ALMA Band 3 and Band 7 observations. As a result, we estimate only the global dust properties of each galaxy. Following the approach adopted in many previous studies \citep{witstok_dual_2022,witstok_empirical_2023}, we model the far-infrared dust spectral energy distribution using a modified blackbody (MBB), as described below.

\begin{figure}
 \centering
 \includegraphics[width=8cm]{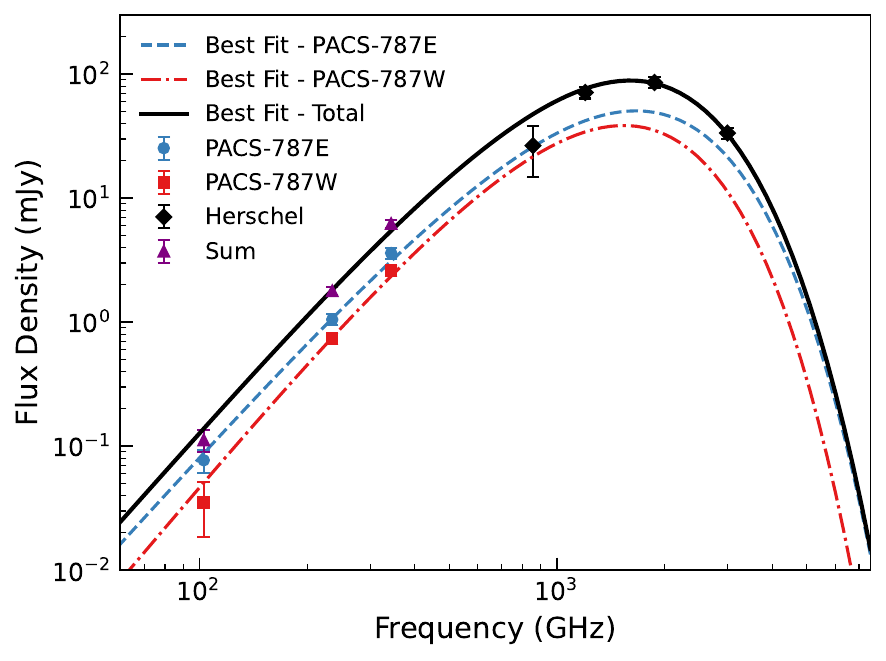}
 \caption{MCMC best-fit dust emission models for the two galaxies. The CO ($J$=5--4) flux ratio is used as an additional constraint on the infrared luminosity ratio of the two galaxies. The black solid line shows the total dust emission (sum of both components), with black diamond symbols indicating the Herschel photometry, which represents the sum of the two galaxies. The blue dashed line with circular markers and the red dash-dotted line with square markers represent the best-fit dust emission of PACS-787E and PACS-787W, respectively. The corresponding ALMA photometry is shown using blue circles for PACS-787E and red squares for PACS-787W, while the purple triangles indicate their summed fluxes, which agree well with the total dust emission model.}
 \label{fig:dust}
 \end{figure}

The integrated flux density $S_{\nu \mathrm{,obs}}$ measured at a specific observed frequency $\nu_\mathrm{obs}$ corresponds to the attenuated blackbody emission from a certain emitting region $A_\mathrm{dust}$ at a given luminosity distance $d_\mathrm{L}$. The blackbody term is corrected for the isotropic cosmic microwave background (CMB) by subtracting the Planck function evaluated at $T_\mathrm{CMB}(z)$. Thus, $S_{\nu \mathrm{,obs}}$ can be expressed as \citep[see also][]{jones_gas_2020,witstok_dual_2022}:

\begin{equation}
S_{\nu, \text{obs}} = \frac{A_{\text{dust}}(1+z)}{D_{\mathrm{L}}^2(z)} \left(1 - \mathrm{e}^{-\tau(\nu)}\right) \left[ B_\nu\left(T_{\mathrm{dust}}\right) - B_\nu\left(T_{\mathrm{CMB}}(z)\right) \right]
\end{equation}

\noindent The opacity term $\tau(\nu)$ is further expressed as $\tau(\nu)=\kappa_{\nu_0}(\frac{\nu}{\nu_0})^{\beta}\frac{M_{\text{dust}}}{A_{\text{dust}}}$. 

For the dust mass absorption coefficient $\kappa_{\nu_0}$ at $\nu_0 = 352.7~\mathrm{GHz}$ ($\lambda_0 = 850~\mu\mathrm{m}$), we follow the methodology described in \citet{fernandez_aranda_spatially_2025}. This approach converts the empirical total gas mass calibration of \citet{scoville_evolution_2014} into a dust opacity by scaling it with a gas-to-dust ratio of 200. We then update this conversion by applying a gas-to-dust ratio of 35 from \citet{silverman_concurrent_2018}, which is from the dynamical modeling of the total (i.e., sum of both galaxies) CO emission of PACS-787. Thus, $\kappa_{\nu_0}=\delta_{\rm GDR}\kappa_{\rm gas;\nu_0}$, and the fitted normalization can equivalently be expressed as $\kappa_{\nu_0}M_{\rm dust}=\kappa_{\rm gas;\nu_0}M_{\rm gas}$. We obtain continuum-based gas masses as $M_{\rm gas;cont}=35M_{\rm dust}$, including helium. These estimates depend on the adopted gas-opacity calibration; they do not independently determine the gas-to-dust ratio.

The three ALMA bands, which lie on the Rayleigh-Jeans tail, are insufficient to constrain the dust temperature, which is sensitive to the peak of the spectral energy distribution. To address this, we include not only the ALMA measurements of the two sources individually but also incorporate Herschel data points, which capture the peak of the dust continuum. Additionally, we use the velocity-integrated CO ($J$=5--4) flux ratio of PACS-787E to PACS-787W as an additional constraint on their total infrared luminosity ratio, assuming the same linear CO ($J$=5--4)--IR conversion for both galaxies \citep{daddi_co_2015}. The constraint includes the measurement uncertainties and an assumed independent 20\% conversion uncertainty for each galaxy.

We use a Python-based Markov chain Monte Carlo (MCMC) package, \texttt{PyMC}, to explore the parameter space and determine the best-fit values for six parameters: dust temperature ($T_{\text {dust}; \text{ E}}$, $T_{\text {dust}; \text{ W}}$), dust emissivity indices ($\beta_{\mathrm{E}}$, $\beta_{\mathrm{W}}$), and logarithmic dust masses ($\log_{10}(M_{\mathrm{dust,E}}/M_\odot)$, $\log_{10}(M_{\mathrm{dust,W}}/M_\odot)$). The continuum likelihood combines six component-resolved ALMA measurements with four blended Herschel measurements, with the latter modeled as the sum of the two components. The summed ALMA fluxes are shown for comparison only. We employ the No-U-Turn Sampler \citep[NUTS;][]{hoffman2014no}, running four chains with 10,000 tuning iterations followed by 50,000 posterior draws per chain.

The best-fit model is shown in Figure~\ref{fig:dust} and the posterior distributions of the six fitted parameters are presented in Appendix~\ref{fig:postmbb}. For PACS-787E, we obtain a dust temperature of $T_{\mathrm{dust}} = 50\pm4$~K, a dust mass of $M_{\mathrm{dust}} = (2.0\pm0.2) \times 10^9\,M_\odot$, and an emissivity index of $\beta = 1.2\pm0.2$. The corresponding values for PACS-787W are $T_{\mathrm{dust}} = 44^{+5}_{-4}$~K, $M_{\mathrm{dust}} = (1.4\pm0.2) \times 10^9\,M_\odot$, and $\beta = 1.4\pm0.2$.

These dust masses correspond to continuum-based gas masses of $M_{\mathrm{gas;cont}} = 35M_{\mathrm{dust}} = 7.1^{+0.8}_{-0.7}\times10^{10}\,M_\odot$ for PACS-787E and $5.1^{+0.6}_{-0.6}\times10^{10}\,M_\odot$ for PACS-787W. We subsequently combine the continuum-based gas masses with the CO ($J$=2--1) luminosities to estimate
\begin{equation}
\alpha_{\rm CO}
\equiv \frac{M_{\rm gas}}{L'_{\rm CO(1-0)}}
= \frac{M_{\rm gas;cont}\,r_{21}}{L'_{\rm CO(2-1)}},
\end{equation}
adopting $r_{21}=0.85$ for both galaxies. The CO ($J$=2--1) measurements are not used in the MBB fit, so this comparison does not impose the previously adopted $\alpha_{\rm CO}=1.3$ on the individual galaxies. We obtain $\alpha_{\rm CO}=2.5^{+0.7}_{-0.5}$ for PACS-787E and $2.1^{+0.7}_{-0.5}$ for PACS-787W, in units of $M_\odot\,(\mathrm{K\,km\,s^{-1}\,pc^2})^{-1}$. This result, nevertheless, remains conditional on the continuum mass calibration and the assumed excitation ratio.

We also applied a simplified version of the modified blackbody model--commonly referred to as the optically thin dust graybody--where the term $(1 - \mathrm{e}^{-\tau(\nu)})$ is approximated as $\tau(\nu)$ under the assumption $\tau(\nu) \ll 1$. The inferred dust temperatures, masses, and emissivity indices are consistent with those obtained using the optically thick model within their 68\% credible intervals.

\subsection{Radio properties}\label{subsec: radio}

Radio emission from SFGs is generally associated with star formation, though it can also be linked to AGN activity \citep[see a review,][]{condon_radio_1992}. \citet{silverman_concurrent_2018} found that the integrated radio and far-infrared emission of PACS-787 is consistent with that expected from star formation, based on a joint fit to Spitzer, Herschel, and VLA 3~GHz data using \texttt{MICHI2}. While the 1.4~GHz image shows only a blended source due to its lower resolution, the VLA 3~GHz image resolves the two galaxies, enabling individual SED modeling for each galaxy with high-resolution ALMA data.

We use \texttt{MICHI2} to model the infrared and radio emission of PACS-787E and PACS-787W individually. Its multi-component fitting allows the stellar, AGN, dust, and radio contributions to be fitted simultaneously, enabling us to constrain the dust emission and assess the contribution of an AGN, which cannot be constrained with the stellar-population model adopted in our \texttt{Bagpipes} analysis. We include the ALMA dust-continuum measurements and VLA 3\,GHz fluxes, together with photometry from HST and JWST to constrain the shorter-wavelength emission. The unresolved Spitzer and Herschel flux densities of the system are treated as upper limits for each galaxy. The results are discussed in Section~\ref{subsec:jet}, and the best-fit SEDs are presented in Appendix~\ref{appendix: sed}.

 \begin{figure}
 \centering
 \includegraphics[width=8cm]{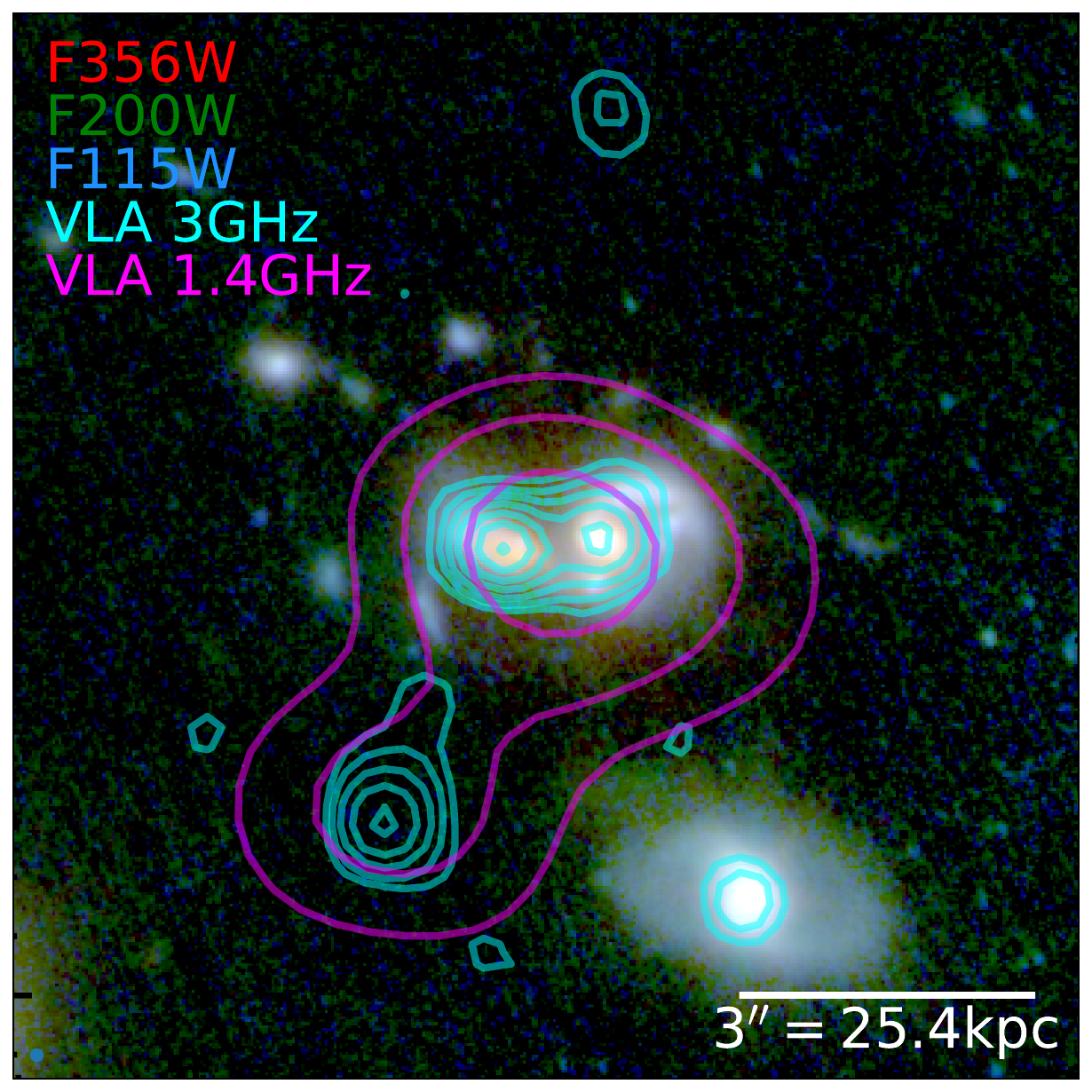}
 \caption{Contours of VLA observations on a large field of the RGB image of PACS-787.}
 \label{fig:radio}
 \end{figure}

\section{Results}\label{sec: results}

\subsection{Smooth and compact ISM}\label{subsec:ism}
Our $uv$-based modeling of the high-quality CO 5--4 and dust continuum observations, presented in Section~\ref{subsec: spergel}, reveals very smooth CO and dust continuum distributions that are well described by two Spergel profiles, with minimal residuals, except for one potential clump. The $uv$-based Spergel model successfully describes the emissions from the halo down to the innermost galactic centers (from 22$^{\prime\prime}$ to 0.03$^{\prime\prime}$ based on the $uv$ coverage of the data).

In ALMA observations, we do not observe any signs of disk fragmentation, as expected in the previous work \citep{silverman_concurrent_2018}, or any significant bridge-like dust emission or extended structure in the western galaxy, except for one notable clump located 3.7~kpc to the south of the western galaxy. This indicates that the bulk of the ISM in both galaxies is concentrated in the two nuclei, with most of the star formation occurring in the heavily dust-obscured central regions rather than in tidal features or off-nuclear clumps. These results are based on a more comprehensive dataset, with wider $uv$ coverage and longer integration time than in \citet{tan_fitting_2024}, and therefore provide a more robust confirmation that star formation in this system is predominantly smooth and centrally concentrated rather than clumpy or widely distributed.

In addition to the previously reported compact nuclear sizes ($<1$~kpc; \citealt{silverman_concurrent_2018}), we estimate the shapes of the gas and dust of both galaxies of this counter-rotating merger pair using the Spergel modeling. The eastern galaxy appears more bulge-like, with S\'ersic indices of n=2.9$\pm0.3$ for CO ($J$=5--4) and n=3.6$\pm0.4$ for dust, whereas the western galaxy has a flatter distribution with lower S\'ersic indices of n=1.6$\pm0.1$ for CO ($J$=5--4) and n=1.9$\pm0.2$ for dust. High S\'ersic indices of CO ($J$=5--4) robustly show that star formation is centrally concentrated. Spatial variations in CO excitation may bias the effective radii and S\'ersic indices measured from CO ($J$=5--4) relative to those of the total molecular gas mass distribution. Nevertheless, the independently fitted high-resolution Band 6 dust continuum also shows compact, centrally concentrated emission, with smaller effective radii and higher best-fit S\'ersic indices than CO ($J$=5--4) in both galaxies. Fitting the lower-resolution CO ($J$=2--1) data with the morphological parameters fixed to those measured from CO ($J$=5--4) also reproduces the central emission with only weak residuals (Appendix~\ref{appendix: co21}), consistent with a compact, centrally concentrated molecular gas in the lower-excitation transition. Although CO excitation, dust temperature, and optical-depth gradients may affect the measured profiles, the combined observational evidence supports our conclusion that the molecular gas in both galaxies is compact and centrally concentrated. Together with the rotationally supported kinematics (Figure~\ref{fig:moments}) and intense nuclear star formation, these morphologies are consistent with ongoing spheroid formation, as discussed in Section~\ref{subsec:bulge}. The enhanced central velocity dispersion in PACS-787E (panels d--f in the top row of Figure~\ref{fig:moments}) is also consistent with this interpretation.

In Figure~\ref{fig:uvtaper}, we highlight the robust detection of an extended faint clump to the south of the western galaxy in CO ($J$=5--4) after applying a \textit{uv} taper. Direct imaging with the full CO ($J$=5--4) data set resolves out such low-density, dim extended features. We inspected all the delivered QA reports and the calibration weblog, and no calibration issues were reported in the final assessment. The southern feature becomes apparent when the longest baselines are downweighted through \textit{uv} tapering, consistent with improved surface-brightness sensitivity to extended emission. Its spatial coincidence with a stellar clump provides additional support. Together, these considerations support retaining the feature in our interpretation. 

We attempted to model this structure in the $uv$ space. However, its low S/N prevented us from robustly measuring its size and S\'ersic index. Instead, we fit this structure and the western galaxy with Gaussians and assess its flux using the Spergel-measured flux of the western galaxy and the flux ratio of their Gaussian models. It contributes $15\pm8$\% of the total intensity of the western system (corresponding to $0.4\pm0.2\,\mathrm{Jy}\,\mathrm{km}\,\mathrm{s}^{-1}$). Meanwhile, the tentative northern clump revealed by a larger $uv$ taper scale contributes $\sim$3\%, assuming its $3\sigma$ detection is contained within a single beam ($\sim0.3^{\prime\prime}$). In total, the fractional CO flux contribution from these clumps is approximately 20\%. Other minor clumps might exist, but their overall contribution is negligible. This is comparable to the fragmentation-induced clumps in the simulations of \citet{faure_hierarchical_2021} when smoothed by observational effects at $\sim0.3^{\prime\prime}$ into a single "giant clump". \citet{faure_hierarchical_2021} noted that while higher spatial resolution can render such clumps undetectable, lower-resolution but deeper observations can reveal clumps that are sufficiently detached from the central component. Crucially, in their simulations, noticeable structural asymmetries emerge for the case of disk fragmentation. In our case, however, the Spergel modeling captures a compact, smooth main component in each galaxy. Although the residuals and the lower-resolution $uv$-tapered images validate the existence of one faint clump, the lack of widespread asymmetry suggests that disk fragmentation is not the primary mechanism here. 

Consequently, leveraging high-dynamic-range observations and the Spergel fitting method, our results indicate that the detected CO ($J$=5--4) and Band 6 dust continuum emission is predominantly smooth and centrally concentrated on the scales probed by our observations rather than a heavily fragmented or clumpy structure, although fainter, lower-excitation, or unresolved substructure may nevertheless remain undetected.

The continuum-based analysis in Section~\ref{subsec:mcmc} suggests substantial gas reservoirs in both galaxies. The inferred gas masses are approximately 1.9 and 1.6 times the CO-based estimates for PACS-787E and PACS-787W, respectively, when the latter adopt $\alpha_{\rm CO}=1.3$. The corresponding continuum-based conversion factors are $\alpha_{\rm CO}\simeq2.5$ and $2.1$, respectively (Table~\ref{tab: properties}). This comparison illustrates the sensitivity of the inferred gas content to the adopted mass calibration. The continuum-based estimates remain conditional on the gas-opacity normalization, the assumed CO excitation ratio, and the CO--IR constraint used in the SED decomposition. We retain the CO-based gas masses for the gas fractions, depletion times, and stability estimates reported below, and discuss the implications of the alternative calibration in Section~\ref{sec: discussion}.

Regarding the dust temperatures, the eastern nucleus, which has a higher S\'ersic index, also has a higher dust temperature in the MBB fit ($50\pm4$~K) than the western nucleus ($44^{+5}_{-4}$~K; Section~\ref{subsec:mcmc}). However, the temperature difference is not statistically significant, and the present data do not establish a relation between dust temperature and central concentration.

\subsection{Morphology of the stellar component}

\begin{figure}
 \centering
 \includegraphics[width=8cm]{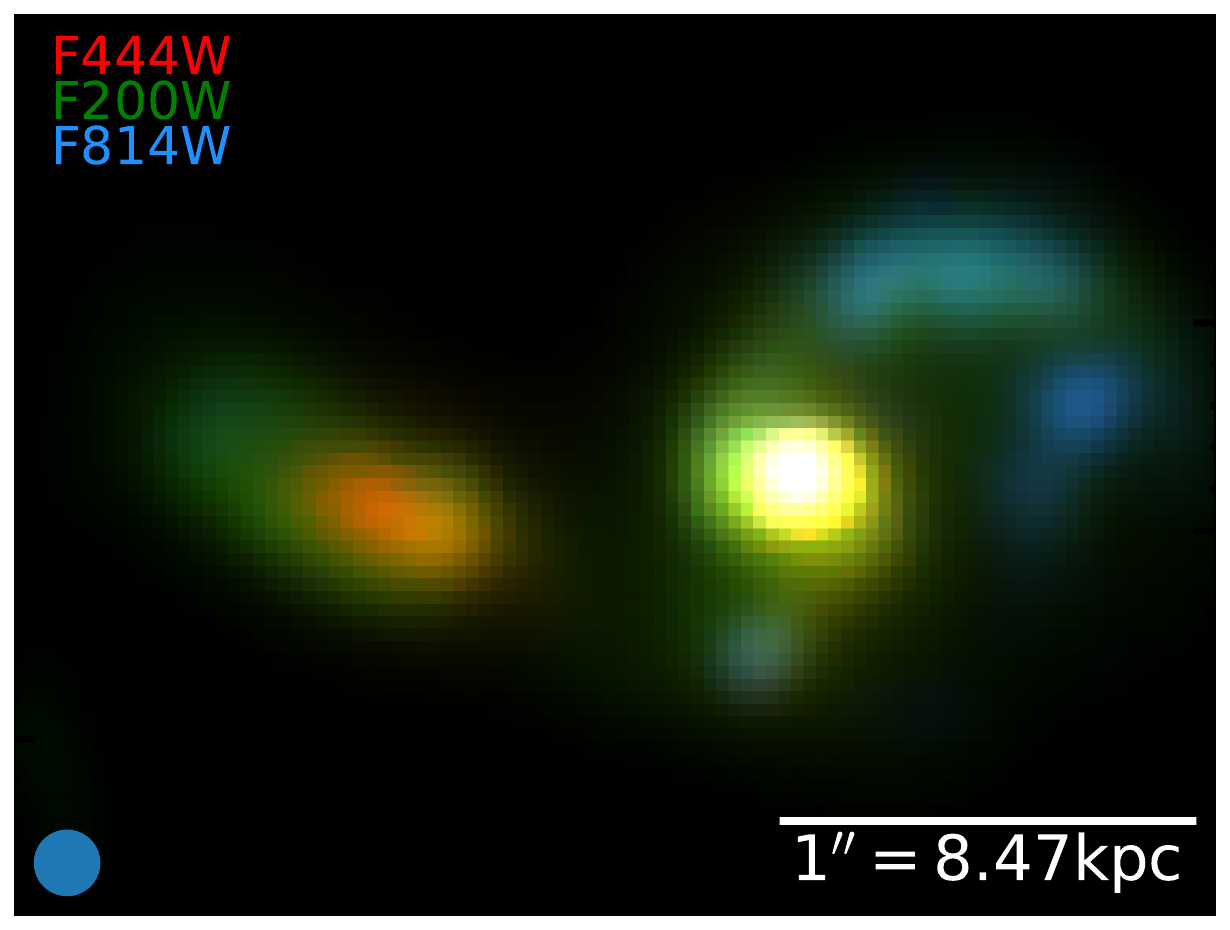}
 \caption{An RGB image consisting of HST/F814W (blue), JWST/F200W (green), JWST/F444W (red). The color scale has been adjusted to highlight the structures. The bluer bands are convolved into the resolution of the reddest band to show structures in consistent resolution.}
 \label{fig:rgb}
 \end{figure}

We present a zoomed-in RGB image combining F814W, F200W, and F444W to highlight the stellar morphology discussed in the following sections (Figure~\ref{fig:rgb}). Prior to combination, the F814W and F200W were convolved to match the PSF of F444W, to ensure that structures traced by different bands are compared at a consistent spatial resolution.

The eastern nucleus appears extremely red and heavily dust-obscured, being barely detected at wavelengths shorter than F200W (Figure~\ref{fig:JWSTobservations}a-e). It also displays a more unusual morphology, characterized by irregular, `green'-colored plume outskirts in Figure~\ref{fig:rgb}. We perform SED fitting based on aperture photometry of this region and find that it is characterized by a star formation history distinct from the nuclear starburst, with a slightly older stellar age (Figure~\ref{fig:sed_plume}), which suggests that these stars may represent debris produced during the current merger passage. We discuss the possible origin of this stellar component in Section~\ref{sec: discussion}. However, to robustly break the age-dust degeneracy, additional IFU observations at rest-frame UV to optical are needed to confirm its star formation history and evolutionary stage.

 In contrast, the face-on western nucleus is less obscured and is surrounded by multiple UV-bright clumps distributed along its curved tidal features. A prominent UV clump south of the western nucleus spatially coincides with a molecular clump detected in CO ($J$=5--4). The morphology of the western galaxy is consistent with that of typical massive starbursts at cosmic noon, exhibiting a centrally concentrated starburst with UV clumps that are barely detected in molecular gas.
 
 Between two nuclei lies an evident stellar bridge, which is highlighted with cyan contours in Figure~\ref{fig:JWSTobservations}d and e. Judging from the 2D projection, one side of the bridge connects to the nucleus of the eastern galaxy, while the other side appears to connect to the CO/UV clump in the western galaxy rather than the galactic core. This configuration suggests that the bridge may host tidally induced gas condensation rather than being a purely stellar tidal feature.

\subsection{Non-circular motions of molecular gas}\label{subsec:3d}

We directly extracted $V_\mathrm{rot}$ and $\sigma$ from a ring at a radius of $\approx 0.9~\mathrm{kpc}$ (Figure~\ref{fig:v_sigma}), which closely matches the effective radii estimated from the $uv$-plane modeling of both the CO ($J$=5–4) lines and the dust continuum. The eastern galaxy exhibits a robust rotation velocity of $V_\mathrm{rot} = 280\pm30~\mathrm{km/s}$ and a velocity dispersion of $\sigma = 80\pm10~\mathrm{km/s}$, yielding a $V_{\mathrm{rot}}/\sigma$ ratio of $3.4\pm0.7$. In contrast, the western galaxy presents a significantly lower rotation velocity of $V_{\mathrm{rot}} = 150^{+40}_{-50}~\mathrm{km/s}$ and $\sigma = 60\pm10~\mathrm{km/s}$ (with a $V_{\mathrm{rot}}/\sigma$ of $2.6^{+1.6}_{-1.1}$). Both galaxies are predominantly rotation-supported ($V_{\mathrm{rot}}/\sigma\sim 3 > 1$), although the eastern component has a higher median $V_{\rm rot}/\sigma$.

In the eastern galaxy (PACS-787E), enhanced velocity dispersion is detected both in the nuclear regions and in the outskirts. In the outskirts, we identify bipolar molecular gas components that exhibit velocities not expected by ordered disk rotation and form an additional broad kinematic component. As shown in the velocity and velocity dispersion residual maps (panels c and f), these anomalous features are highlighted with solid gold and cyan circles. They are spatially aligned along a common axis between the kinematic major and minor axes, and are robust against variations in the disk modeling parameters. These kinematic anomalies are also noticeable in the major-axis position--velocity diagram presented in Figure~\ref{fig:pv}.

To quantify these kinematics, we extract spectra using apertures with a size equal to half of the FWHM of the beam (0.035$^{\prime\prime}$). As displayed in the middle row of Figure~\ref{fig:moments}, the foreground smoothed lime spectra clearly deviate from the background reference spectra (grey dashed lines) taken from symmetric positions opposite across the major axis. Furthermore, the detected profile cannot be accounted for by the underlying disk rotation, as the best-fit model spectrum extracted from the anomaly position (blue dot-dashed line) fails to reproduce this additional broad velocity component. Notably, the detected additional features deviate significantly from the rotating disk model, reaching high-velocity offsets of approximately 300--400~$\mathrm{km\,s^{-1}}$ and 400--500~$\mathrm{km\,s^{-1}}$ for the respective bipolar components. Alternative models with higher initial velocity dispersion and thinner $Z_0$ consistently reproduce these signatures, indicating that the detected components are intrinsic to the data rather than artifacts of the modeling. We therefore identify the anomalies in the outskirts as potential molecular outflows launched from the nucleus, and we further discuss their implications for feedback and structural evolution in Section~\ref{sec: discussion}.

In addition, the spatial morphology of the central velocity dispersion enhancement closely resembles the geometry of the 4th kinematic ring. We stress that this central structure is highly insensitive to variations in both inclination and scale height ($Z_0$). Adopting a lower inclination or thinner $Z_0$ does not diminish the prominence of the dispersion residuals along the major axis; instead, it artificially introduces more positive residuals along the minor axis. This distinct geometric behavior indicates that the enhanced central dispersion is likely tied to the intrinsic bulge structure of the galaxy, which cannot be fully accounted for by our thick-disk kinematic model.

In contrast, the western galaxy shows velocity dispersion residuals primarily in its outer regions. These features are spatially complex and asymmetric. Compared to the bipolar structure observed in the eastern galaxy, the kinematic signatures in the western component are less coherent and may reflect perturbations associated with the eastern galaxy, tidal tail, or nearby clump.

In addition, because PACS-787W is more spatially extended, its outer regions inherently suffer from a lower S/N during the modeling process. As a result, 3D-BAROLO may fail to capture the faint line wings in these outer rings, leading to an artificially lower $\sigma$ \citep[as demonstrated by mock simulations in][]{lee_disk_2025}; this is clearly reflected in the sharp drop observed in the outermost ring in the left panel of Figure~\ref{fig:v_sigma}. Consequently, we refrain from claiming the nature of the enhanced $\sigma$ in the outer rings in PACS-787W. We instead speculate that these signatures might reflect non-circular gas motions, though it remains unclear whether they represent genuine kinematic disturbances or are merely artifacts introduced by observational limitations.

\subsection{Radio jets}\label{subsec:jet}

From our SED fitting from UV to radio, we find no evidence of radio excess in either galaxy, suggesting that the radio emission is fully accounted for by star formation. However, in addition to PACS-787, we identify two radio sources located approximately $\sim$~20~kpc to the south and north of the system, aligned toward the eastern galaxy. These sources lack counterparts in any other available datasets--including HST, JWST, and ALMA--suggesting that they are likely radio hotspots, possibly bipolar radio jets ejected from the merging galaxy pair, based on their positions. The southern radio hotspot is more prominent and is included in both the 1.4~GHz and 3~GHz VLA radio catalogs \citep{schinnerer_vla-cosmos_2010,smolcic_vla-cosmos_2017}, with high signal-to-noise ratios (S/N = 7 and 18, respectively). In contrast, the northern hotspot is detected only in the VLA 3~GHz observation, at a modest significance of S/N~$\sim$~5.

The southern hotspot exhibits a lobe-like morphology at the $5\sigma$ level and is brighter than its northern counterpart, with a larger projected extent toward the eastern galaxy. Their morphology is consistent with them being Fanaroff-Riley Class II jets, corresponding
to powerful jets that produce well-defined double lobes \citep{fanaroff_morphology_1974}.

We further calculate the radio spectral index of the southern hotspot using its flux measurements at 1.4~GHz and 3~GHz, adopting the definition $S_\nu \propto \nu^{\alpha}$:

\begin{equation}
\alpha = \frac{\log S_{3\,\mathrm{GHz}} - \log S_{1.4\,\mathrm{GHz}}}{\log(3\,\mathrm{GHz}) - \log(1.4\,\mathrm{GHz})}.
\end{equation}

\noindent This hotspot has a spectral index of $\alpha = -0.23 \pm 0.37$. We do not quantitatively apply this result for interpretations or attempt to determine the break frequency of the jets or their radiation ages, because we do not have additional observations at lower or higher frequencies (e.g., from LOFAR or broad-band VLA) that resolve the central galaxy and the hot spots to allow robust spectral aging model fits \citep[e.g.,][]{harwood_spectral_2013,zhong_revisiting_2023}. However, qualitatively, this relatively flat two-point slope indicates that, within the limited 1.4--3~GHz range, there is no strong evidence of spectral steepening consistent with a synchrotron aging break below this band \citep[e.g.,][]{harwood_spectral_2015}. Such a flat spectrum may reflect either a young electron population or the superposition of multiple electron age components in the beam.

\section{Discussion}\label{sec: discussion}

ALMA, HST, and JWST observations reveal PACS-787 as a system undergoing an intense, yet organized, phase of star formation during a gas-rich major merger at z = 1.525. Despite clear signatures of non-circular motions in the kinematic fields (Figure~\ref{fig:moments}), both galaxies retain predominantly rotationally-supported molecular gas components ($V_{\mathrm{rot}}/\sigma\sim 3$) and exhibit remarkably smooth CO and dust continuum morphologies. The bulk of these ISM components is centrally concentrated within compact ($<1$~kpc) nuclear regions, where extreme star formation is taking place and bulges are likely forming, while tidal features and disk fragmentation seem to contribute little to the overall gas and dust budget (Figure~\ref{fig:spergel}).  At the same time, large-scale radio jets associated with past AGN activity in the eastern galaxy (Figure~\ref{fig:radio}) do not appear to have any substantial (negative) impact on the ongoing star formation.

These spatially resolved observations provide a rare opportunity to reveal, in detail, the physical processes regulating structural transformation, gas dynamics, and feedback during an early stage of a major merger shortly after the first close passage at high redshift. Given the short gas depletion timescale of $\sim50$~Myr, our data catch this massive system in a rapid, transformative phase of stellar mass assembly via extreme starburst, well before the final coalescence and potential subsequent quenching mechanisms take effect.

In the following, we first examine how gravitational torques during the merger reshape the global structure of the system. We then discuss the physical processes that regulate this phase, focusing on the role of feedback mechanisms. Finally, we place PACS-787 in a broader evolutionary context by comparing it with the Dragonfly Galaxy \citep{emonts_dragonfly_2015}, a massive system at a later merger stage and similar redshift. Through this framework, we explore how the impact of major mergers on star formation, feedback, and galaxy structure evolves across different merger stages.

\subsection{Merger-driven structural transformation}\label{subsec:bulge}

While turbulence is jointly driven by feedback and the release of gravitational energy via internal motions \citep[e.g.,][]{brucy_large-scale_2020, fensch_role_2021,nusser_regulation_2022,ginzburg_evolution_2022}, the large-scale structural transformation of a merger system is significantly influenced by gravitational torques. These torques redistribute angular momentum and give rise to tidal tails, bridges, clumps, and bulges in formation \citep[e.g.,][]{toomre_galactic_1972, barnes_fueling_1991, barnes_transformations_1992, mihos_gasdynamics_1996}, as observed in PACS-787 (Figure~\ref{fig:JWSTobservations} d-e). Such processes naturally generate asymmetric stellar structures and may lead to lopsidedness, which is prevalent among star-forming galaxies at cosmic noon \citep{bail_jwstceers_2024}. For instance, the southern clump of the western galaxy contains both stars and CO gas and lies at one end of the stellar bridge, judged by the 2D projection (Figure~\ref{fig:JWSTobservations}e).

In PACS-787, while both galaxies have very similar baryonic mass (sum of $M_*$ and $M_\mathrm{gas}$), the asymmetries differ between the two galaxies, likely reflecting differences in orbital configuration and internal kinematics, as suggested by \citet{ren_long_2020}. The eastern galaxy exhibits an asymmetric ``bluer'' plume extending to the northwest from the red nucleus (Figure~\ref{fig:rgb}). Under the hypothesis of an older stellar age, this component is likely dominated by pre-existing stars displaced into the halo. In contrast, the western galaxy shows a large-scale curved tidal tail with multiple UV clumps, which may represent a mixture of stripped older stars and newly formed stars triggered by gas compression \citep{renaud_starbursts_2014}.

Despite these prominent large-scale asymmetries, the bulk of the ongoing star formation and mass assembly remains concentrated in the nuclear regions. This centrally concentrated mode of growth is consistent with the compact spheroidal starbursts identified in simulations \citep[e.g.,][]{barnes_transformations_1992,hernquist_structure_1992} and observational modeling of high-redshift star-forming galaxies. For example, \citet{tan_situ_2024} modeled a large sample of star-forming galaxies at cosmic noon and identified a substantial number of compact spheroidal starbursts that directly contribute to bulge formation. The two galaxies in PACS-787 are included in the Tan et al. sample and are not outliers in terms of their axis ratio, radii, and S\'ersic indices, as analyzed in \citet{tan_fitting_2024} and in this work. Their compact radii and high S\'ersic indices indicate that the bulge is currently in formation, and a spheroid will likely form after the final coalescence.

The presence of centrally concentrated, rotating gas components in PACS-787 \citep{silverman_concurrent_2018} qualitatively aligns with expectations from merger simulations, which predict efficient angular momentum redistribution and enhanced central gas inflows during such interaction phases \citep{toomre_mergers_1977}. However, many simulations also predict that the gas during these intensive interaction stages becomes strongly dispersion-dominated or breaks into giant, turbulent clumps \citep[e.g.,][]{bournaud_hydrodynamics_2011}, or the starburst happens when the gas eventually re-forms into a coherent, rotationally supported disk at a later stage once the gas cools and re-settles \citep[e.g.,][]{barnes_formation_2002, robertson_merger-driven_2006}. In contrast, the molecular gas in PACS-787 remains predominantly rotationally supported ($V/\sigma\sim3$) along with the intense nuclear starburst after the first passage. Although \citet{sparre_zooming_2016} demonstrate two galaxies in their high-resolution cosmological zoom-in simulation have an SFR peak at around 10-30~kpc separation, the starburst is less extreme and spatial extent of gas is larger, which is different from PACS-787. This coexistence of compact spheroidal star formation and marginally (un)stable rotating gas demonstrates that our high-resolution observations could provide crucial constraints for numerical simulations aiming to accurately reproduce the detailed kinematic and morphological structure of gas-rich mergers.

\subsection{Feedback mechanisms}

\subsubsection{Ongoing feedback likely dominated by star formation}\label{subsec:stellarfeedback}

Stellar feedback refers to the momentum and energy injected into the interstellar medium by supernovae, stellar winds, and radiation pressure associated with star formation. Their effects can be seen locally as strong molecular outflows in a number of nearby ULIRGs  \citep[e.g.,][]{sturm_massive_2011,fluetsch_properties_2021}. However, at high-z, \citet{barfety_phibss_2025} conducted a thorough search for molecular outflows in a sample of 154 typical massive SFGs with CO detections at $z=0.5$-2.6, yet found no evidence for outflow signatures.

The anomalous emission in PACS-787E is interpreted as an additional kinematic component superposed on the regular disk emission, rather than a displacement of the main disk line. Its paired off-axis distribution, excess line wings relative to the rotating-disk model, and persistence across the tested disk models favor a bipolar molecular-outflow interpretation. These morphological and kinematic properties resemble those of spatially resolved bipolar molecular outflows in local mergers, such as NGC~3256 \citep{sakamoto_infrared-luminous_2014}. A central starburst can drive a wind whose geometry is shaped by the stratified surrounding ISM \citep{mac_low_superbubbles_1988,strickland_starburst-driven_2000}, providing a plausible physical mechanism for the observed structure. Together, the observational evidence favors a bipolar molecular outflow, with the compact nuclear starburst as a plausible driving source. Merger-induced tidal or streaming contributions cannot, however, be uniquely excluded by the current data.

Therefore, PACS-787E is similar to cases at cosmic noon where molecular outflows are seen \citep{brusa_molecular_2018,herrera-camus_molecular_2019} but without an obvious AGN, thus plausibly associated with stellar feedback. The uniqueness of PACS-787 may lie in its configuration: a pair of merging, dual extreme starbursts with compact star formation and strong tidal interactions, which are visible in the rest-frame optical (Figure~\ref{fig:JWSTobservations}).

Quantifying the mass loading factor of the outflow using the CO ($J$=5--4) transition is challenging. The excitation conditions of CO ($J$=5--4) vary significantly across different environments \citep{daddi_different_2010}, and the conversion from CO ($J$=5--4) luminosity to molecular gas mass requires assumptions on both the excitation ratio and $\alpha_{\rm CO}$, introducing substantial systematic uncertainties. As a result, we are unable to robustly constrain the mass loading factor of the molecular outflow based on the current data. Consequently, we cannot quantitatively rule out the additional power source of the molecular outflow (broad wing in the middle row of Figure~\ref{fig:moments}), such as weak or heavily obscured AGN activity, or interaction-driven dynamical processes, by comparing the mass loading factor with the theoretical values given the spatial density of SFR. 

Nevertheless, the observed kinematic properties suggest that the outflow, while capable of removing a fraction of the molecular gas and producing detectable signatures, does not significantly disrupt the overall rotating components nor strongly suppress ongoing star formation. Such behavior appears more consistent with moderate stellar-driven feedback than with energetically dominant AGN feedback. This scenario differs from the large-scale, massive, ejective outflow associated with a merger at a similar redshift reported by \citet{puglisi_titanic_2021}, where a substantially larger fraction of gas appears to be expelled. Conversely, such stellar feedback could help remove gas with higher angular momentum, thereby making the gas more compact, preferentially favoring bulge growth, and reducing disk fragmentation.

As shown in Figure~\ref{fig:moments}, both nuclei are well reproduced by the \barolo models, confirming that they host rotationally supported structures. Although the western nucleus exhibits a relatively "hotter" disk (V/$\sigma\sim$ 2-3), both systems remain marginally rotation-dominated.

To assess their gravitational stability, we compute the Toomre Q parameter \citep{toomre_gravitational_1964},
\begin{equation}
Q = \frac{\kappa \sigma}{\pi G \Sigma_{\rm gas}},
\end{equation}
where $\kappa$ is the epicyclic frequency (for a flat rotation curve $\kappa \simeq \sqrt{2}\,V/R$), $\sigma$ is the velocity dispersion, and $\Sigma_{\rm gas}$ is the gas surface density derived from the CO-based gas mass and disk geometry. Following \citet{genzel_sins_2011}, if we express the gas surface density in terms of the gas fraction, one obtains
\begin{equation}
Q = \frac{\sqrt{2}}{f_{\rm gas}} \frac{\sigma}{V}.
\label{eq:q_fg}
\end{equation}

We define $f_{\rm gas}=M_{\rm gas}/(M_{\rm gas}+M_*)$ using the CO-based gas masses and SED-based stellar masses. The rotation velocity $V$ and velocity dispersion $\sigma$ are taken from the ring at $R=0.904~\mathrm{kpc}$, approximately the effective radius. We propagated the measurement uncertainties with $5\times10^5$ Monte Carlo realizations. The unrounded kinematic values and their error intervals were read from the adopted \barolo outputs. Gas and stellar masses were sampled from approximations to their reported uncertainty distributions, with stellar mass sampled in logarithmic space before conversion to linear mass. Assuming independent input distributions, we calculated $f_{\rm gas}$ and $Q$ for each realization.

The resulting medians and 16th--84th percentile intervals are $Q_{\rm E}=0.78^{+0.28}_{-0.19}$ and $Q_{\rm W}=1.30^{+0.79}_{-0.43}$. The median estimates lie below and above unity, suggesting gravitational instability in E and a more stable configuration in W, respectively. However, both intervals include $Q=1$, so the current uncertainties do not securely place the two galaxies on opposite sides of the nominal stability threshold.

We assessed the sensitivity to the assumed geometry separately through the $q_0$ tests. These comparisons were performed at the same ring radius of approximately $0.9~\mathrm{kpc}$, with $f_{\rm gas}$ held fixed for each galaxy. Within the test grid, $V_{\rm rot}/\sigma$ and $Q$ vary by up to approximately 23\% and 21\%, respectively, relative to the $q_0=0.5$ (E) and $q_0=0.3$ (W) cases. Both galaxies retain $V_{\rm rot}/\sigma > 1$ throughout the grid. Although lower assumed $q_0$ values generally yield slightly lower inferred $Q$, the corresponding $Q$ values remain below unity for PACS-787E and above unity for PACS-787W.

\subsubsection{Evidence for past but currently weak AGN feedback}

AGN feedback is commonly described as operating in two distinct modes: a radiative (or quasar) mode associated with luminous nuclear activity that influences the ISM, and a kinetic (or jet) mode characterized by powerful radio outflows that influence the circumgalactic medium (CGM) \citep[see][for reviews]{fabian_observational_2012,kormendy_coevolution_2013}. The observational signatures in PACS-787 are most naturally interpreted in the context of the latter.

The presence of two radio hotspots provides compelling evidence that the system previously hosted AGN activity. The morphology and properties of the hotspots are consistent with Fanaroff-Riley Class~II radio jets, which are typically associated with powerful, collimated outflows produced during episodes of strong AGN activity \citep{fanaroff_morphology_1974}. In particular, the southern hotspot exhibits a lobe-like structure at the $5\sigma$ level. Its higher brightness and larger projected extent toward the eastern galaxy suggest that this jet component is oriented closer to the line of sight, consistent with relativistic boosting effects \citet{arshakian_jet_2004}.

These hotspots are detected at projected distances of $\sim$20 kpc from the galaxy pair and are aligned toward the eastern galaxy, suggesting that this galaxy is responsible for launching the jets. The line connecting the two hotspots is offset from the galaxy center by 0.$35^{\prime\prime}$ (2.94 kpc). This distance is approximately an order of magnitude smaller than the physical distance between the lobes and the galactic center. If such an offset were attributed to the bulk motion of the host galaxy, it would require an implausibly large transverse velocity relative to the jet propagation timescale. We therefore conclude that the observed misalignment is unlikely to arise from galaxy motion. A plausible explanation is jet bending, an occasionally observed phenomenon in radio galaxies \citep[e.g.,][]{richards_kiloparsec-scale_2015}. In the case of PACS-787, it may be caused by disturbed magnetic fields, which may naturally arise in a strongly interacting system. Alternatively, the misalignment could reflect interactions with the CGM or a changing jet direction caused by precession. Precessing jets have been identified in other merging galaxies, such as VV~340a \citep{kader_precessing_2026}. The present hotspot morphology does not uniquely distinguish these possibilities, and the origin of the misalignment therefore remains uncertain.

As relativistic particles propagate outward, such jets are expected to interact with the CGM and may disrupt or heat inflowing cold gas accretion. This scenario implies that the eastern galaxy was already gas-rich prior to the current merger phase, and that external gas accretion could have been suppressed during an earlier stage of the interaction.

Using the gas mass and SFR estimated from the CO 2--1 and CO 5--4 flux, we estimate gas depletion timescales of $\sim$50~Myr for both galaxies. If the radio jets were capable of heating the surrounding halo and inhibiting efficient gas accretion on timescales of order of $\sim100$Myr, the system would eventually exhaust its remaining gas reservoir and move towards quenching. In this sense, AGN feedback may have contributed to regulating gas supply at earlier stages of the merger in the jet mode.

In addition, we find no clear evidence for the presence of an influential AGN at the current stage. While the western galaxy exhibits a slightly elevated [N II]/H$\alpha$ ratio and a tentative X-ray detection \citep[see Appendix in][]{silverman_concurrent_2018}, existing radio and submillimeter measurements show no radio excess beyond that expected from star formation. Neither galaxy displays convincing signatures of AGN-related dust heating. In particular, dust temperatures derived from MBB fitting in Section~\ref{subsec:mcmc} indicate that the western galaxy, despite its elevated [N II]/H$\alpha$ ratio, has a slightly lower dust temperature than the eastern galaxy, suggesting that the possible AGN is not exerting a strong influence on the ISM relative to star formation by its radiation.

\subsection{Merger Sequence: Comparison with the Dragonfly Galaxy}

The Dragonfly Galaxy is a massive wet merger system at $z=1.92$ with extreme infrared and radio luminosities that has been extensively studied over the last decade \citep[e.g.,][]{emonts_dragonfly_2015,emonts_co-rich_2015,zhong_revisiting_2023,zhong_revisiting_2024}. It has undergone its second pericentric passage and hosts two counter-rotating components with a projected separation of less than 5~kpc, making it a possible later-stage analogue of PACS-787 in terms of merger stage \citep{zhong_revisiting_2023,zhong_revisiting_2024}.

Direct quantitative comparisons between the two systems are not necessarily robust. Despite its lower stellar and gas mass compared to PACS-787, the Dragonfly Galaxy exhibits a star formation rate approximately twice as high. Nevertheless, both systems share the same underlying nature: they are gas-rich wet mergers between comparably massive galaxies. The key difference is that the Dragonfly Galaxy is observed at a later merger stage, where more extreme dynamical and feedback-driven phenomena are present.

The ISM components of the Dragonfly Galaxy are compact ($\sim1$~kpc), consistent with ongoing bulge formation, similar to PACS-787. However, unlike PACS-787, the Dragonfly Galaxy is in a significantly more turbulent phase, characterized by dynamically hotter disks, prominent extended molecular tails, and much stronger radio activity. It is classified as a dual radio AGN. A nearby radio hotspot has been identified as a young radio jet based on multi-band radio observations. A monopolar molecular outflow is detected perpendicular to the jet axis and is likely induced by the radio jet. This outflow represents a clear example of jet-mode AGN feedback capable of efficiently removing molecular gas from the host galaxy \citep{zhong_revisiting_2024}.

This comparison highlights a potential tension in our understanding of gas consumption along the merger sequence. If the Dragonfly Galaxy, caught after its second pericentric passage, is indeed an evolutionary descendant of systems like PACS-787, it raises the fundamental question of how a substantial molecular gas reservoir is sustained through multiple dynamical stages despite the possible elevated star formation activity right after its first pericentric passage like PACS-787. Given the intense starburst activity and high gas fraction observed in the Dragonfly Galaxy, substantial gas reservoirs may survive through multiple merger stages. One possibility is that gas masses in starburst galaxies are larger than inferred when adopting low $\alpha_{\rm CO}$ values, as suggested by our continuum-based estimates for PACS-787. Such reservoirs could help sustain star formation or fuel renewed bursts during subsequent merger stages. Continued cold gas accretion from the CGM may also contribute to sustaining the reservoir if the CGM remains unaffected by feedback like the jets that we observe in PACS-787 after its first passage. To finally address this question, systematic, statistical surveys of gas fractions across a well-defined sequence of high-redshift mergers are required, akin to established frameworks in the local Universe \citep[e.g.,][]{sargent_molecular_2025}.

\section{Conclusions}\label{sec: conclusions}

We have presented a comprehensive multi-wavelength analysis of the major-merger-induced double starburst PACS-787 at $z=1.525$, combining sub-kpc ALMA and JWST/NIRCam imaging with VLA radio observations. These data reveal a system observed shortly after the first pericentric passage, where both galaxies retain largely intact gaseous disks while simultaneously hosting intense, compact starburst activity in their nuclei. 

The $uv$-plane modeling with Spergel profiles successfully reproduces both the dust and molecular gas emission from their galactic center to the halo, revealing a smooth, compact, and highly concentrated ISM characterized by high S\'ersic indices ($n\sim2$-3) and small effective radii (approximately 1~kpc). Even so, a CO clump is revealed in the south of the western galaxy, cospatial with a stellar clump.

Using two-component MBB models constrained by our $uv$-derived ALMA continuum fluxes, Herschel photometry, and the CO ($J$=5--4) flux ratio, we infer dust temperatures of approximately 50 and 44~K for PACS-787E and PACS-787W. The continuum-based gas masses suggest that the previously adopted $\alpha_{\rm CO}$ may be underestimated.

The CO ($J$=5--4) morphology and kinematics indicate that the cold gas remains primarily rotation-supported, despite the presence of molecular outflow signatures in the eastern galaxy. The coexistence of ordered rotation and favored bipolar outflows suggests that stellar feedback is plausibly already active, yet has not disrupted the overall disk stability. Instead, intense gravitational torques likely efficiently funnel gas inward to build the bulges rather than destroying the disks, or at least not yet.

From JWST imaging, we identify prominent tidal stellar features in both galaxies. The western galaxy hosts an extended curved tidal tail with multiple UV clumps, while the eastern galaxy exhibits a plume-like tidal structure consistent with an older stellar population, potentially tracing the early formation of the stellar halo.

VLA observations reveal radio hotspots offset by $\sim20$~kpc from the galaxy pair, indicative of past AGN jet activity. However, the absence of clear AGN signatures in the mid-infrared, radio cores, or hot dust SEDs suggests no clear evidence for a dominant current AGN contribution. Instead, AGN feedback likely operates primarily on larger scales, plausibly by heating the CGM and suppressing further cold gas accretion rather than directly regulating ongoing star formation in the nuclei.

Overall, PACS-787 provides a rare, spatially resolved view of compact nuclear starbursts, largely intact rotating gas disks, prominent tidal structures, potential molecular outflows, and powerful radio jets coexisting during an early major-merger stage at cosmic noon. These observations support a scenario in which central bulge growth, tidal redistribution, and feedback proceed simultaneously. Rapid consumption of the existing molecular gas could eventually drive the system toward quiescence, particularly if feedback heats the CGM and suppresses further gas accretion. By resolving these processes together shortly after the first pericentric passage, PACS-787 extends studies focused primarily on local systems and provides a benchmark for models of merger-driven galaxy evolution.

\begin{acknowledgements}
      We gratefully acknowledge the anonymous referee's constructive comments, which helped improve the quality of this paper.
      We sincerely thank Xiaoyang Chen and Yoshinobu Fudamoto for their advice on ALMA data reduction. We are grateful to Connor Bottrell and Hassen Yesuf for helpful discussions on galaxy mergers.
      AJB acknowledges funding from the “FirstGalaxies” Advanced Grant from the European Research Council (ERC) under the European Union’s Horizon 2020 research and innovation program (Grant agreement No. 789056). QT acknowledges support from the NSFC under grant 12573013. Kavli IPMU was established by World Premier International Research Center Initiative (WPI), MEXT, Japan. Z.L. is supported by the Global Science Graduate Course (GSGC) program of the University of Tokyo and IDEX (Initiatives d'Excellence) grant by Universit\'e Paris-Saclay. This work was supported by JSPS Research Fellowships for Young Scientists (Grant-in-Aid for JSPS Fellows) Grant Number JP26KJ0828.
\end{acknowledgements}

%
\bibliographystyle{bibtex/aa} 
\bibliography{PACS-787} 

\begin{appendix}




\onecolumn

\section{The integrated SED fitting using \texttt{Bagpipes} and \texttt{MICHI2}}\label{appendix: sed}
\begin{figure*}[h!]
    \centering
    {\includegraphics [width=16cm]{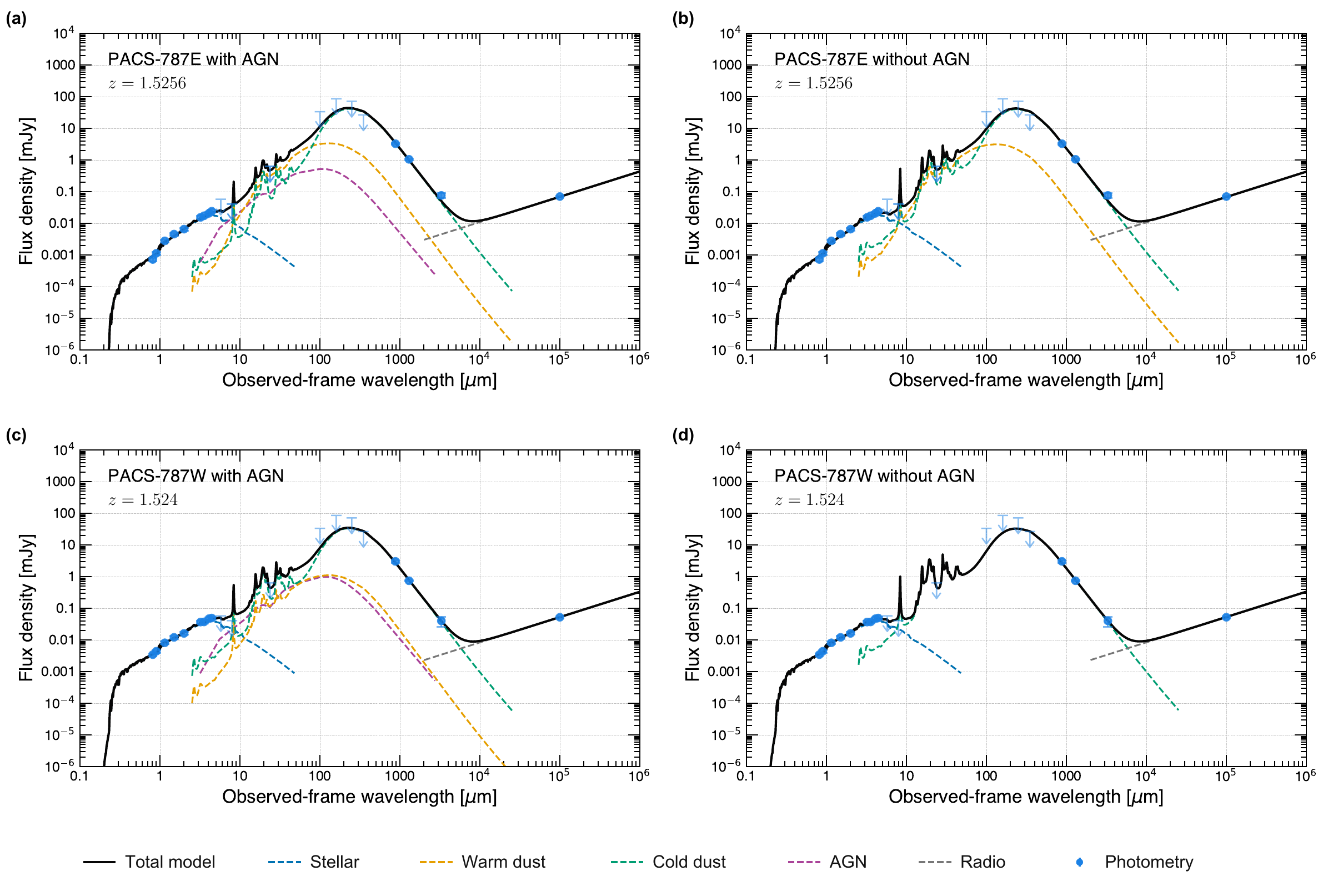}}
     \caption{Best-fit integrated SEDs obtained with \texttt{MICHI2} for PACS-787E (top) and PACS-787W (bottom), with an AGN component included (left) and excluded (right). The emission components are identified by the color-coded legend at the bottom.}
      \label{fig:michi2}
\end{figure*}

This appendix presents the integrated SED fitting results obtained with \texttt{MICHI2} and \texttt{Bagpipes}, together with the SED fit to the plume-like structure around PACS-787E. Figure~\ref{fig:michi2} shows the \texttt{MICHI2} fit incorporating photometry from HST, JWST, Spitzer, Herschel, ALMA, and the VLA. Since the Spitzer and Herschel observations do not resolve PACS-787E and PACS-787W, we adopt the total flux densities of the system as upper limits for each galaxy to constrain its mid- and far-infrared continuum emission. \texttt{MICHI2} simultaneously models five emission components: stellar, warm dust, cold dust, AGN, and radio emission. The fits with and without an AGN component show no significant differences, and the VLA measurements are well reproduced by the star-formation-related radio component of the SED model.

\begin{figure*}[t]
    \centering
    \begin{subfigure}[b]{0.32\textwidth}
        \centering
        \includegraphics[width=\linewidth]{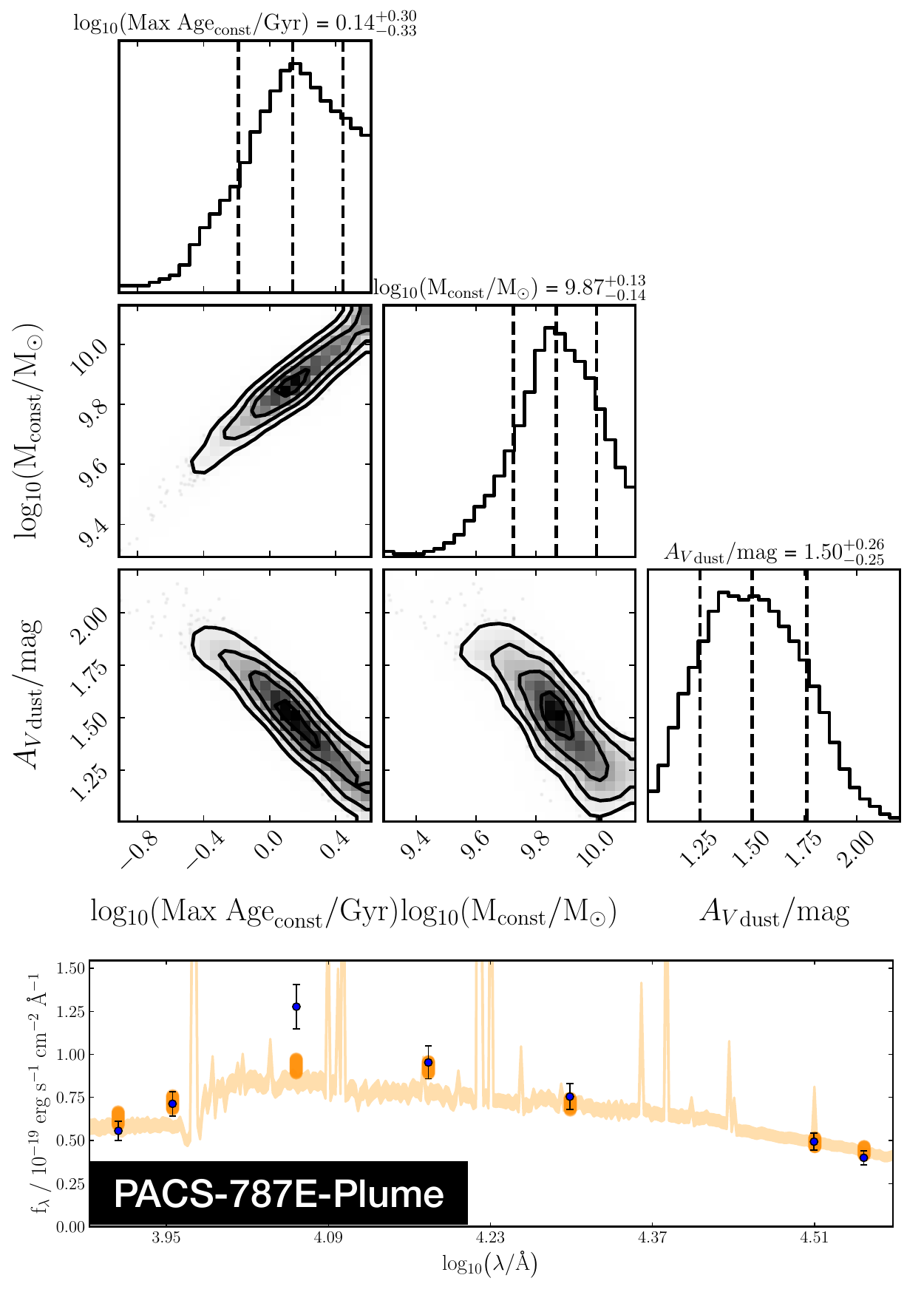}
        \caption{Plume-like feature}
        \label{fig:sed_plume}
    \end{subfigure}\hfill
    \begin{subfigure}[b]{0.32\textwidth}
        \centering
        \includegraphics[width=\linewidth]{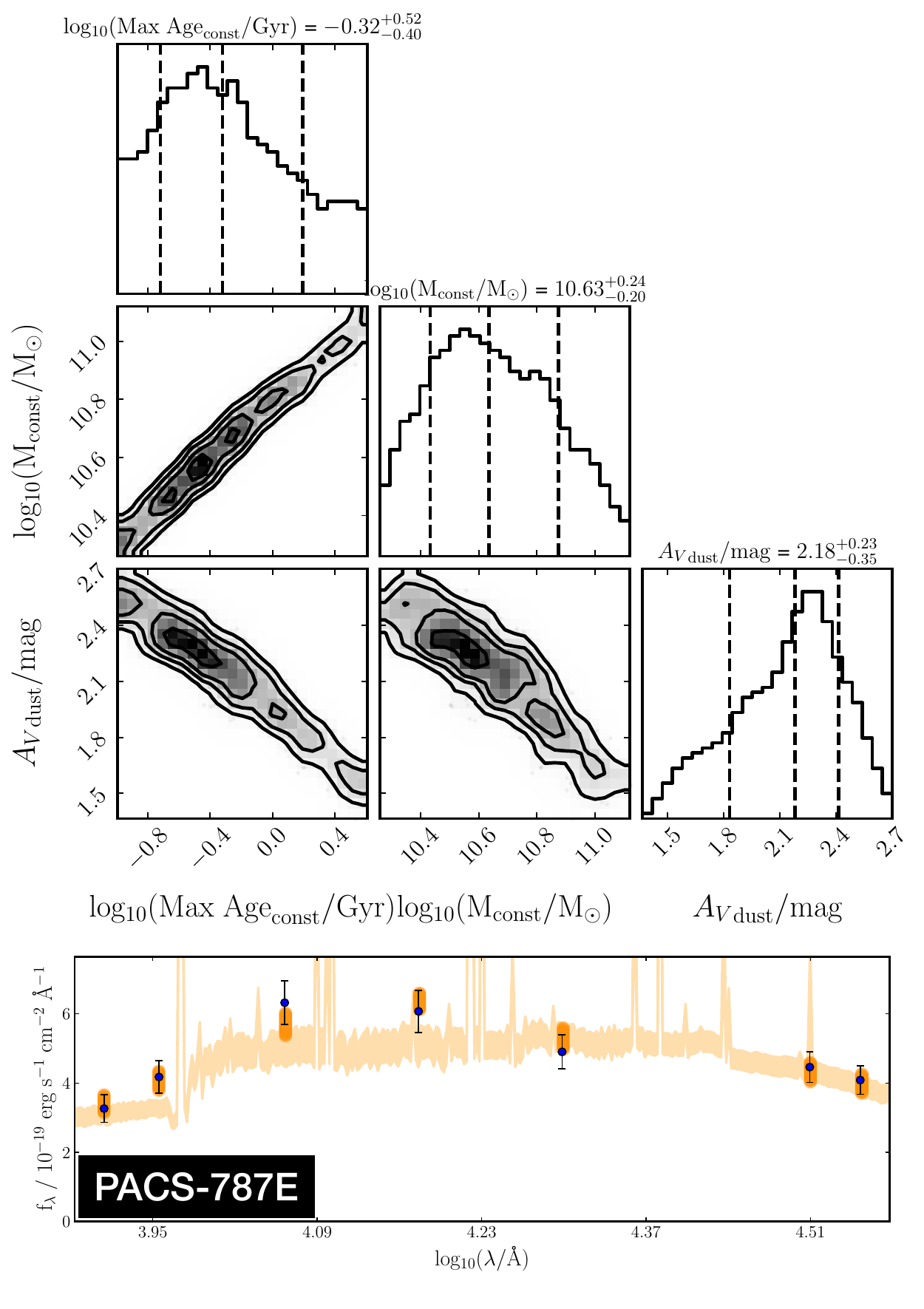}
        \caption{PACS-787E}
        \label{fig:sed_787e}
    \end{subfigure}\hfill
    \begin{subfigure}[b]{0.32\textwidth}
        \centering
        \includegraphics[width=\linewidth]{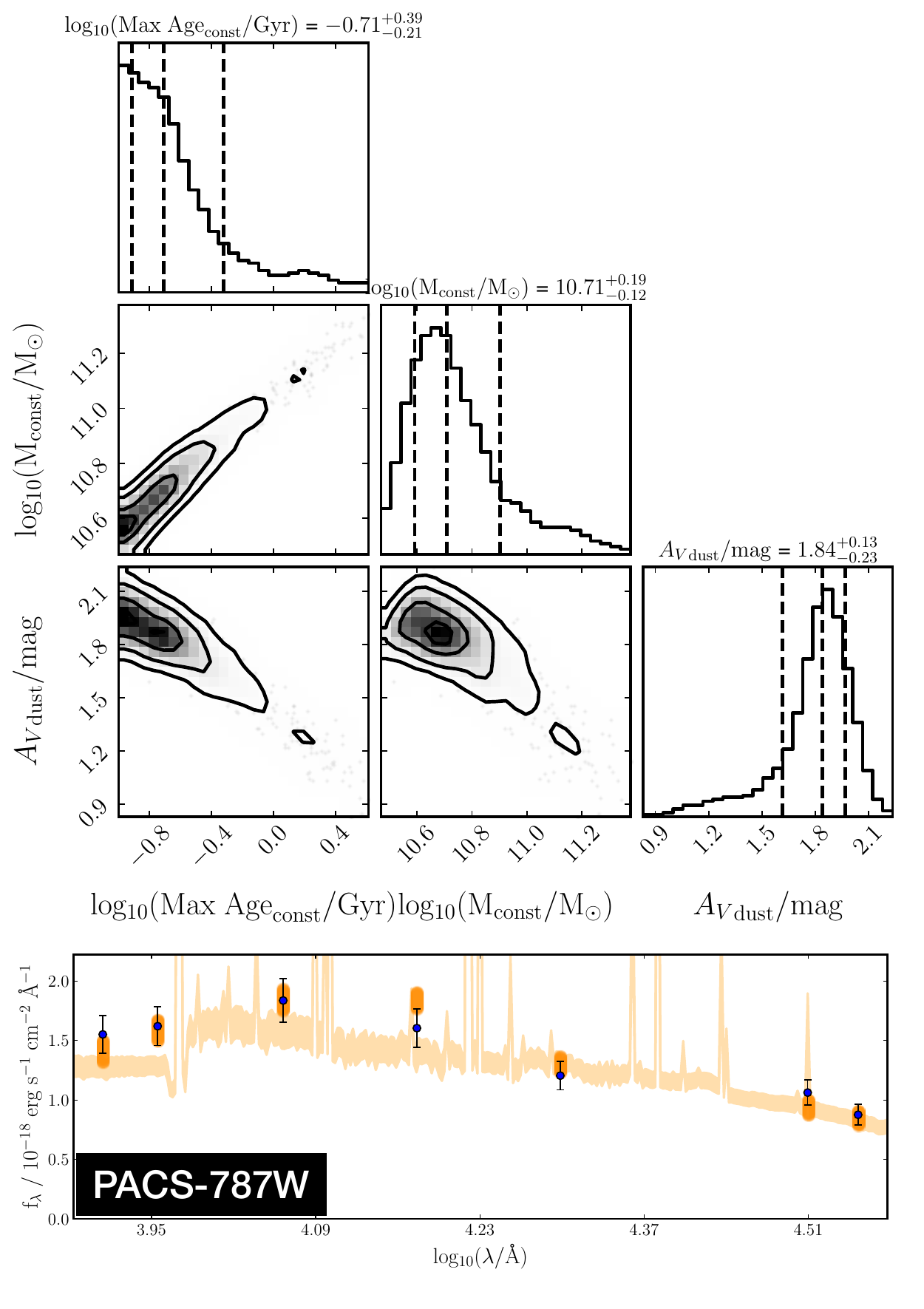}
        \caption{PACS-787W}
        \label{fig:sed_787w}
    \end{subfigure}

    \caption{SED fitting results obtained with \texttt{Bagpipes} for the plume-like structure in PACS-787E (left), PACS-787E (middle), and PACS-787W (right). The top panels show the posterior distributions and parameter correlations, while the bottom panels show the best-fit SEDs. Blue circles with error bars represent the observed aperture photometry, and orange points and lines show the model photometry and spectra, respectively. For the plume-like feature, the input photometry was measured within a $0.2^{\prime\prime}$ aperture centered on the selected region.}\label{fig:sed_bagpipes}
\end{figure*}

Figure~\ref{fig:sed_bagpipes} presents the resulting SED fits and posterior distributions for PACS-787E, PACS-787W, and the plume-like feature in PACS-787E. The plume fit uses aperture photometry of the selected region and complements the morphological analysis in the main text. Its best-fit stellar age is older than that inferred for PACS-787E as a whole, consistent with a possible origin as merger debris. However, the parameter uncertainties and age--dust degeneracy limit firm conclusions about the stellar age and star formation history of this feature.

It is also worth noting that the photometry in F410M and F444W may be contaminated by dust or AGN emission. Therefore, to ensure a clean constraint on the stellar component as shown in Figure~\ref{fig:michi2}, we only use data up to F356W in the fitting with \texttt{Bagpipes} (Figure~\ref{fig:sed_bagpipes}).

\FloatBarrier

\section{Residuals from the Spergel fit to the CO (2--1) data}\label{appendix: co21}

\begin{figure*}[h!]
    \centering
    {\includegraphics [width=16cm]{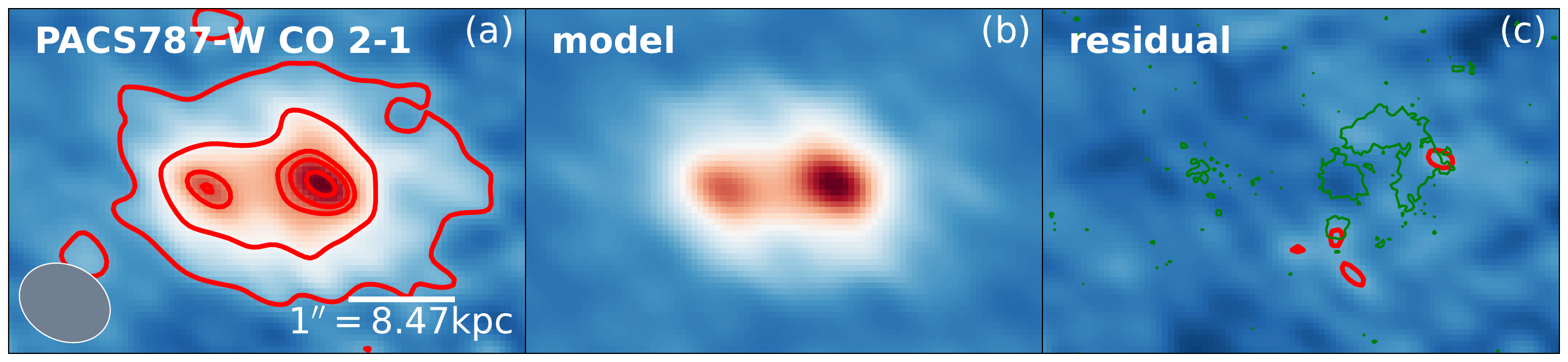}}
     \caption{The raw image, model, and residual of the Spergel model fitting to the visibility of CO ($J$=2-1), focusing on the western galaxy. The red contours in panel (a) are plotted at levels of 3, 9, 15, 17, and 20$\,\times\,\sigma_{\mathrm{rms}}$, where $\sigma_{\mathrm{rms}} = 0.04\mathrm{Jy}\,\mathrm{beam}^{-1}\,\text{km}\,\text{s}^{-1}$. In panel (c), the residual associated with the western galaxy peaks south of the model shown in panel (b), while the central region of the western galaxy remains largely free of significant residuals. The green contours show the rest-frame UV emission traced by HST F814W.}
      \label{fig:co21}
\end{figure*}

Figure~\ref{fig:co21} presents the CO ($J$=2--1) data, best-fit Spergel model, and residuals for PACS-787W. These observations complement the higher-resolution CO ($J$=5--4) observations discussed in the main text by providing a lower-excitation tracer of the molecular gas. However, the coarser angular resolution of the CO ($J$=2--1) observations limits our ability to resolve substructures.

\FloatBarrier

\section{Supplementary PV diagrams for the \barolo kinematic modeling}
\label{appendix:barolo}

\begin{figure*}[t]
    \centering
    \includegraphics[width=0.8\textwidth]{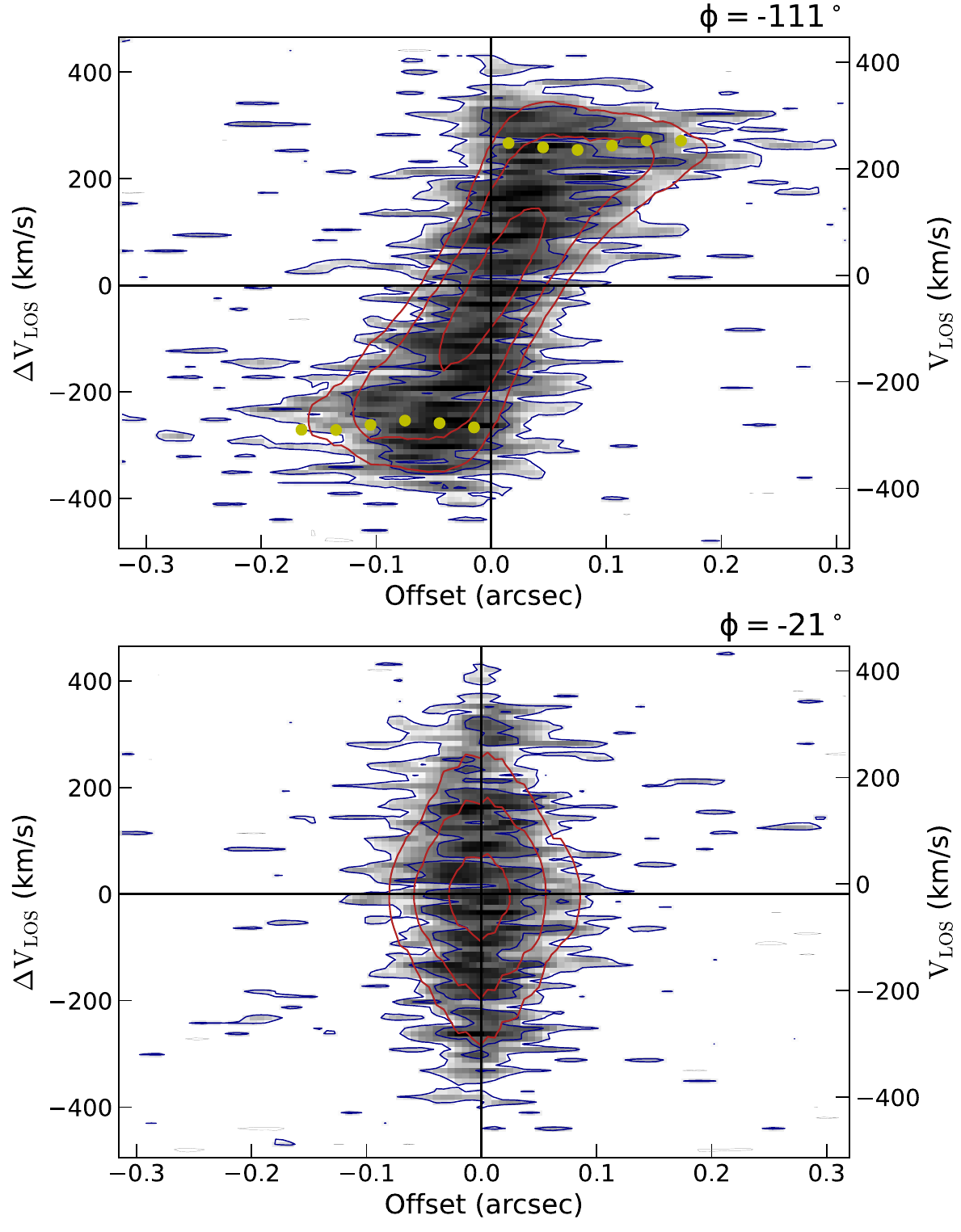}
    \caption{PV diagrams of PACS-787E along the major axis (top; $\phi = -111^\circ$) and minor axis (bottom; $\phi = -21^\circ$). The grayscale maps show the observed emission. Blue contours trace positive emission at $[1, 2, 4] \times 3\sigma$, while gray contours mark $-3\sigma$ emission. Red contours show the best-fit rotating disk model obtained with \barolo. Yellow circles in the major-axis diagram indicate the projected rotation velocities of the fitted rings. Emission at receding line-of-sight velocities relative to the systemic velocity is detected on both sides at the galaxy center at small spatial offsets and may be associated with the bipolar outflows. The increased velocity width near zero offset along the minor axis may indicate a central bulge component.}
    \label{fig:pv}
\end{figure*}

This appendix presents supplementary position--velocity (PV) diagrams for the \barolo kinematic modeling discussed in the main text. Figure~\ref{fig:pv} compares the observed emission with the best-fit rotating disk model along the major and minor axes of PACS-787E, providing an additional view of the kinematics and departures from the model.

\FloatBarrier 

\section{Posteriors of the modified black-body model}

This appendix presents the posterior distributions of the parameters of our two-component MBB model. The fit combines the spatially separated continuum flux densities of the two galaxies in three ALMA bands with their combined flux densities in four Herschel bands. An additional constraint on their relative infrared luminosities is provided by the CO ($J$=5--4) flux ratio, assuming a linear CO--IR conversion with independent 20\% conversion uncertainties for each galaxy.

\begin{figure*}[h!]
    \centering
    {\includegraphics [width=14cm]{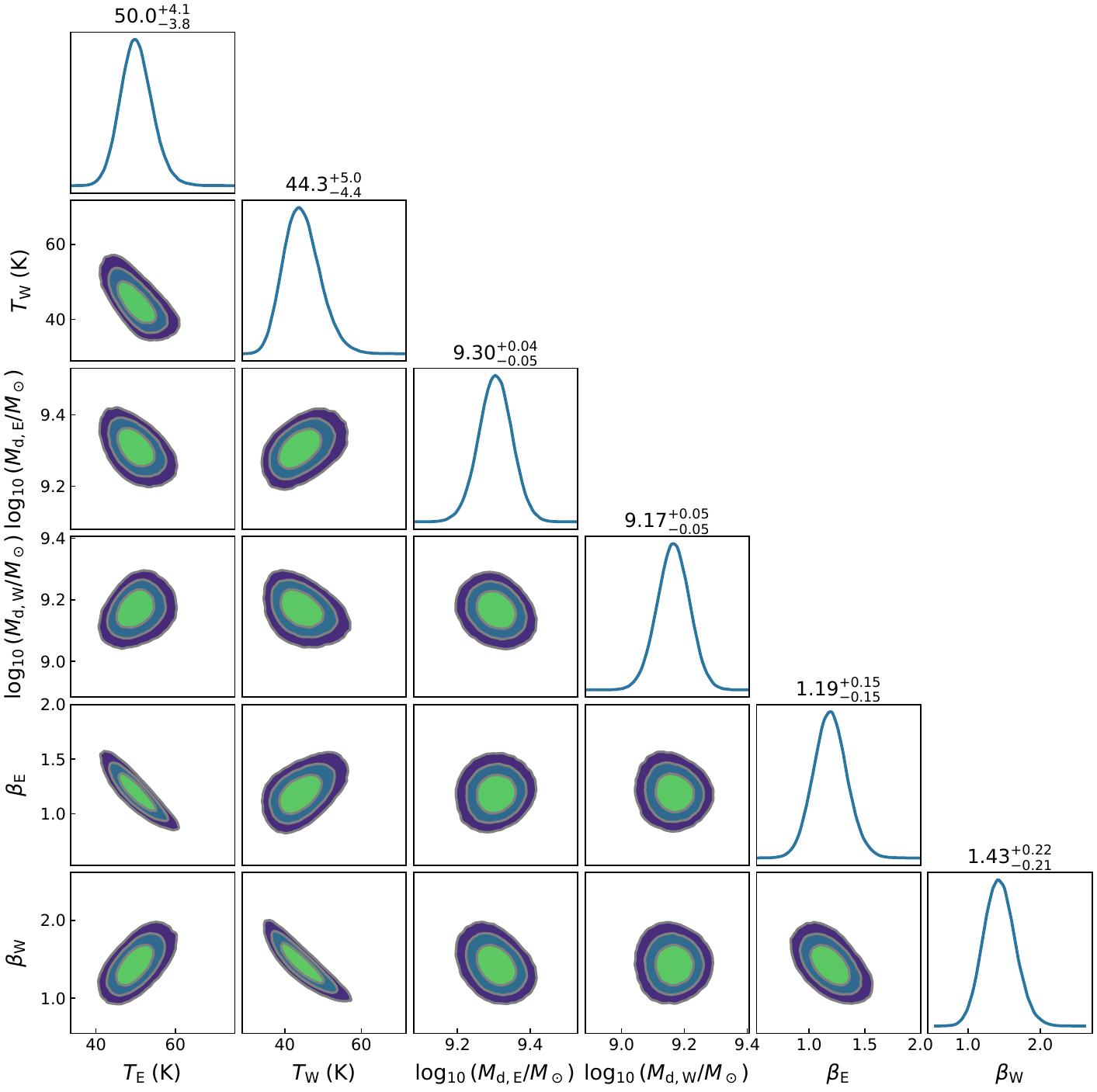}}
     \caption{Posterior distributions from the two-component MBB analysis. The parameter correlations illustrate the degeneracies in the decomposition of the blended far-infrared emission.}
      \label{fig:postmbb}
\end{figure*}

\clearpage

\end{appendix}
\end{document}